\documentclass[lettersize,journal]{IEEEtran}
\usepackage{amsmath,amsfonts}
\usepackage{algorithm}
\usepackage{algpseudocode}
\usepackage{array}
\usepackage[caption=false,font=normalsize,labelfont=sf,textfont=sf]{subfig}
\usepackage{textcomp}
\usepackage{stfloats}
\usepackage{url}
\usepackage{verbatim}
\usepackage{graphicx}
\usepackage{cite}
\usepackage{enumitem}
\usepackage{booktabs} % For better table lines (\toprule, \midrule, \bottomrule)
\usepackage{siunitx} % For units like GHz, dBm, m
\usepackage{pifont}
\newcommand{\yes}{\ding{51}}
\newcommand{\no}{\ding{55}}
\usepackage[table]{xcolor}
\usepackage{booktabs,tabularx}
\usepackage[colorlinks=true,    % 
            linkcolor=blue,     % 
            citecolor=blue,     %
            urlcolor=blue,      %
            anchorcolor=blue]{hyperref}

\renewcommand{\eqref}[1]{\hyperref[#1]{\textup{(\ref*{#1})}}}
\usepackage{orcidlink}   

\begin{document}

\title{Joint Design of Transmit and Pinching Beamforming for Multi-User Wideband Pinching Antenna Systems}

% \author{Tianyu Li\,\orcidlink{0009-0008-0926-5431}, Kah Chan Teh\,\orcidlink{0000-0002-1973-2565},~\IEEEmembership{Senior Member,~IEEE,} Tee Hiang Cheng\,\orcidlink{0000-0003-1833-4992},~\IEEEmembership{Senior Member,~IEEE,} Yanyu Cheng\,\orcidlink{0000-0001-9104-9376},~\IEEEmembership{Senior Member,~IEEE,} and Yue Geng\,\orcidlink{0009-0004-1387-6711},~\IEEEmembership{Graduate Student Member,~IEEE}

\author{Tianyu Li, Kah Chan Teh, Tee Hiang Cheng, Yanyu Cheng and Yue Geng
\thanks{Tianyu Li, Kah Chan Teh, Tee Hiang Cheng, Yanyu Cheng, and Yue Geng are with the School of Electrical and Electronic Engineering, Nanyang Technological University, Singapore 639798 (e-mail: tianyu015@e.ntu.edu.sg; ekcteh@ntu.edu.sg; ethcheng@ntu.edu.sg; ycheng022@e.ntu.edu.sg; yue014@e.ntu.edu.sg).}
}



\maketitle

\begin{abstract}
The pinching antenna system (PASS) offers a promising approach to spatial channel reconfiguration in high-frequency wireless communications through flexible antenna deployment along waveguides. However, most existing beamforming designs for PASS have been developed under narrowband assumptions. In wideband transmission, waveguide dispersion and frequency-dependent free-space propagation can disrupt the phase alignment achieved at the center frequency. In this paper, we investigate the joint design of transmit and pinching beamforming for wideband multiuser communications with multiple waveguides. We formulate a sum-rate maximization problem to determine a common set of pinching antenna (PA) positions over the entire band and the precoders for individual subcarriers. To solve this highly coupled nonconvex problem, we develop a Riemannian interior-point manifold optimization (RIPMO) framework that exploits the structure of the transmit power and PA deployment constraints. By combining product manifold optimization with a primal–dual Riemannian trust-region method (PDRTR), the proposed framework enables joint updates of the precoders and PA positions to exploit their coupling. Numerical results show that optimizing PA positions solely at the center frequency offers limited gains in wideband transmission, whereas the proposed RIPMO framework consistently achieves higher sum spectral efficiency than the considered practical benchmark schemes.
\end{abstract}


\section{Introduction}

\IEEEPARstart{F}{uture} wireless networks are expected to exploit the abundant spectrum available in millimeter-wave and higher-frequency bands to support increasingly bandwidth-intensive services \cite{wang2023road}. Alongside efforts to make use of wider frequency bands, considerable research has been devoted to improving spectral efficiency to meet the growing demand for higher transmission rates. In this context, multiple-input multiple-output (MIMO) \cite{marzetta2010noncooperative}, \cite{elhoushy2022cell}, \cite{wang2024tutorial} has become a cornerstone of modern wireless communications, exploiting spatial degrees of freedom (DoFs) to transmit multiple data streams over the same time-frequency resources and thereby achieve substantially higher data rates. However, the utilization of fixed-position antennas (FPAs) restricts the ability of conventional MIMO systems to further exploit the spatial DoFs offered by the wireless channel.

To overcome the inherent spatial limitations of conventional FPAs, recent research has explored a range of flexible-antenna technologies for wireless channel reconfiguration, including reconfigurable intelligent surfaces (RISs) \cite{wu2019intelligent}, \cite{wu2020beamforming}, movable antennas (MAs) \cite{zhu2024modeling}, \cite{zhu2024performance}, and fluid antennas (FAs) \cite{wong2021fluid}, \cite{wong2023slow}. By dynamically reconfiguring the propagation environment or antenna positions, these technologies can achieve notable gains in spectral efficiency. Nevertheless, many such systems remain susceptible to severe free-space path loss and line-of-sight (LoS) blockage, while high implementation costs and limited flexibility in scaling the number of antenna elements can further constrain their practical deployment. In this context, the pinching antenna system (PASS) offers an alternative approach to spatial reconfiguration, combining a broad range of selectable radiation positions with a modular architecture that allows additional radiating elements to be deployed at low incremental hardware cost \cite{Ding2025FlexibleAntenna}, \cite{liu2026tutorial}. Initially prototyped by NTT DOCOMO \cite{suzuki2022pinching}, PASS guides signals along a low-loss dielectric waveguide and couples a portion of the guided signal into free space through pinching antennas (PAs) formed by attaching small dielectric elements to the waveguide. Through pinching beamforming, PASS can optimize the locations of these radiation points along the waveguide to establish favorable LoS links, thus mitigating the effects of blockage and reducing large-scale path loss \cite{Wang2025PinchingAntenna}. More importantly, the capability of jointly optimizing baseband and pinching beamforming allows PASS to coordinate digital precoding with spatial channel reconfiguration, providing greater flexibility in transmission design and the potential for improved spectral efficiency \cite{zhao2026pinching}.

\subsection{Related Work}
The aforementioned advantages have motivated investigations into transmission and beamforming design for point-to-point PASS communications. In \cite{xu2025rate}, a low-complexity two-stage algorithm was developed for single-waveguide rate maximization by combining closed-form PA placement for path-loss reduction with subsequent refinement for phase alignment, achieving rates close to the exhaustive-search benchmark. For transmission over multiple waveguides, an adjustable power radiation model was introduced in \cite{xu2026power}, together with a globally optimal joint design of transmit beamforming and discrete PA activation for power minimization. The numerical results showed that activating equal numbers of PAs across waveguides closely approached the globally optimal performance. The tradeoff between spectral and energy efficiency was further investigated in \cite{zhou2026spectral}, where optimal PA positions were shown to be independent of transmit beamforming, enabling PA placement and transmit power to be optimized in two stages.

The superiority of PASS over conventional FPA systems has also been demonstrated in multi-user communications. By jointly optimizing transmit and pinching beamforming, the penalty-based alternating optimization algorithm proposed in \cite{Wang2025PinchingAntenna} was shown to substantially reduce the transmit power required to meet the minimum rate requirement of each user. Beyond transmit power minimization, a fractional programming-based block coordinate descent (FP--BCD) algorithm was proposed in \cite{bereyhi2026mimo} for weighted sum-rate maximization in both uplink and downlink transmission. In \cite{Sun2026MultiuserBeamforming}, the authors further reduced the computational cost through an element-wise optimization algorithm based on closed-form linear beamformers, with the zero-forcing design achieving rates close to those of FP--BCD. Learning-based approaches were also explored, including a dual-learning framework guided by the Karush–Kuhn–Tucker (KKT) conditions in \cite{Xu2026JointTransmitPASS} and a gradient meta-learning algorithm in \cite{Zhou2026GradientMetaLearning}. The former reduced online computation by reconstructing transmit beamformers in closed form from learned dual variables, while the latter accelerated convergence and reduced sensitivity to initialization by learning gradient-based update rules from losses averaged across channel realizations. In addition, penalty dual decomposition \cite{zhao2026pinching} and Riemannian manifold optimization \cite{li2026joint} were adopted for max-min fairness optimization, demonstrating that PASS can achieve substantially higher minimum user rates than conventional FPA systems.

\begin{table}[t]
  \centering
  \caption{Comparison of Representative PASS Studies}
  \label{tab:pass_literature}
  \footnotesize
  \setlength{\tabcolsep}{2.5pt}
  \setlength{\heavyrulewidth}{0.60pt}
  \setlength{\lightrulewidth}{0.35pt}
  \setlength{\aboverulesep}{0pt}
  \setlength{\belowrulesep}{0pt}
  \renewcommand{\arraystretch}{1.24}
  \newcommand{\PASSrowrule}{\specialrule{0.28pt}{0pt}{0pt}}

  \arrayrulecolor{black}
  \begin{tabularx}{\columnwidth}{
    l!{{\color{black}\vrule width 0.28pt}}
    *{6}{>{\centering\arraybackslash}X}
    !{{\color{black}\vrule width 0.28pt}}
    >{\centering\arraybackslash}X
  }
    \toprule
    \textbf{Feature}
    & \cite{xu2025rate} & \cite{Wang2025PinchingAntenna} & \cite{bereyhi2026mimo} & \cite{zhao2026pinching} & \cite{Xiao2025FrequencySelective} & \cite{jiang2026switched}
    & \textbf{Ours} \\
    \midrule

    Wideband
    & \no & \no & \no & \no & \yes & \yes & \yes \\
    \PASSrowrule

    Waveguide Dispersion
    & \no & \no & \no & \no & \yes & \no & \yes \\
    \PASSrowrule

    Multiple Waveguides
    & \no & \yes & \yes & \yes & \no & \no & \yes \\
    \PASSrowrule

    Multiuser
    & \no & \yes & \yes & \yes & \no & \no & \yes \\
    \PASSrowrule

    Joint Beamforming
    & \no & \yes & \yes & \yes & \no & \no & \yes \\

    \bottomrule
  \end{tabularx}
\end{table}

\subsection{Motivation and Contributions}
It is worth noting that the preceding studies have primarily relied on narrowband channel models, which cannot fully characterize the frequency-selective behavior of PASS in wideband transmission. To address this limitation, a frequency-selective channel model accounting for waveguide dispersion was developed in \cite{Xiao2025FrequencySelective}, revealing substantial variations in achievable rates across different subcarriers. In \cite{jiang2026switched}, the authors further investigated wideband terahertz transmission by optimizing PA-cluster placement to account for performance variations across the operating band. Nevertheless, extending wideband PASS beyond single-user transmission is of particular interest in more general wireless scenarios, where multiple waveguides can be leveraged to support spatial multiplexing among users. The joint design of transmit and pinching beamforming for spectral efficiency maximization in this setting remains insufficiently explored. We summarize the comparison between this work and representative existing studies in Table~\ref{tab:pass_literature}.

To fill this gap, we develop a unified optimization framework for wideband multiuser PASS that accounts for frequency-dependent propagation while exploiting the flexibility offered by PA placement. The main contributions of this work are summarized as follows.
\begin{itemize}
    \item We investigate the joint transmit and pinching beamforming design for wideband multiuser PASS with multiple waveguides. By characterizing the frequency-dependent phase misalignment, we show that PA positions favorable for coherent combining at the center frequency may incur substantial combining losses on other subcarriers. To account for this effect while mitigating multiuser interference, we formulate a sum-rate maximization problem to jointly design the PA positions shared across the entire band and the precoders for individual subcarriers.
    \item We develop a Riemannian interior-point manifold optimization (RIPMO) framework that exploits the inherent structure of the PA deployment constraints and the coupling between transmit and pinching beamforming. A gap-based reparameterization reduces the original PA deployment constraints to unit-norm constraints and a single affine inequality per waveguide, thereby facilitating the construction of a product manifold space (PMS). On this PMS, a primal–dual Riemannian trust-region (PDRTR) method is developed to solve the barrier subproblems by incorporating local curvature into the joint search direction.
    \item Numerical results reveal that optimizing PA positions solely at the center frequency offers limited gains in wideband transmission, whereas the proposed RIPMO framework consistently achieves higher sum spectral efficiency than the considered practical benchmark schemes. The benefits of exploiting the coupling between precoders and PA positions become more pronounced in the presence of multiuser interference. Moreover, the performance gains observed with increasing numbers of waveguides suggest that the proposed framework can more effectively exploit the additional spatial DoFs.
\end{itemize}
\subsection{Organization and Notation}
The rest of this paper is organized as follows. Section \ref{Sec:system} presents the system and signal models of wideband multiuser PASS. Section \ref{Sec: problem} analyzes the frequency-dependent phase misalignment and formulates the joint transmit and pinching beamforming optimization problem. Section \ref{Sec:method} develops the proposed RIPMO framework and analyzes its convergence and computational complexity. Numerical results and discussions are provided in Section \ref{Sec:results}, followed by the conclusion in Section \ref{Sec:conclusion}.

\subsubsection*{Notation}
Vectors and matrices are denoted by lowercase and uppercase boldface letters, respectively. For a matrix $\mathbf{A}$, $\mathbf{A}^T$, $\mathbf{A}^H$ and $\mathbf{A}^*$ denote its transpose, Hermitian transpose and complex conjugate, respectively. The \(d\times d\) identity matrix is denoted by \(\mathbf I_d\), and the modulus of a scalar is denoted by \(|\cdot|\). The Euclidean norm and Frobenius norm are denoted by \(\lVert\cdot\rVert\) and \(\lVert\cdot\rVert_F\), respectively. The operators \(\Re\{\cdot\}\), \(\operatorname{tr}(\cdot)\), and \(\mathbb E[\cdot]\) denote the real part, trace, and expectation, respectively. The operator \(\operatorname{diag}(\cdot)\) extracts the diagonal entries of a matrix as a vector, whereas \(\operatorname{Diag}(\cdot)\) forms a diagonal matrix from a vector. The operators \(\max(\cdot)\) and \(\min(\cdot)\) return the maximum and minimum, respectively. The imaginary unit is denoted by \(\mathrm j\), and \(\mathcal{CN}(0,\sigma^2)\) denotes a circularly symmetric complex Gaussian distribution with zero mean and variance \(\sigma^2\).

\section{System Model}\label{Sec:system}
\subsection{System Architecture and Channel Model}
\begin{figure}[!t]
\centering
\includegraphics[width=\linewidth]{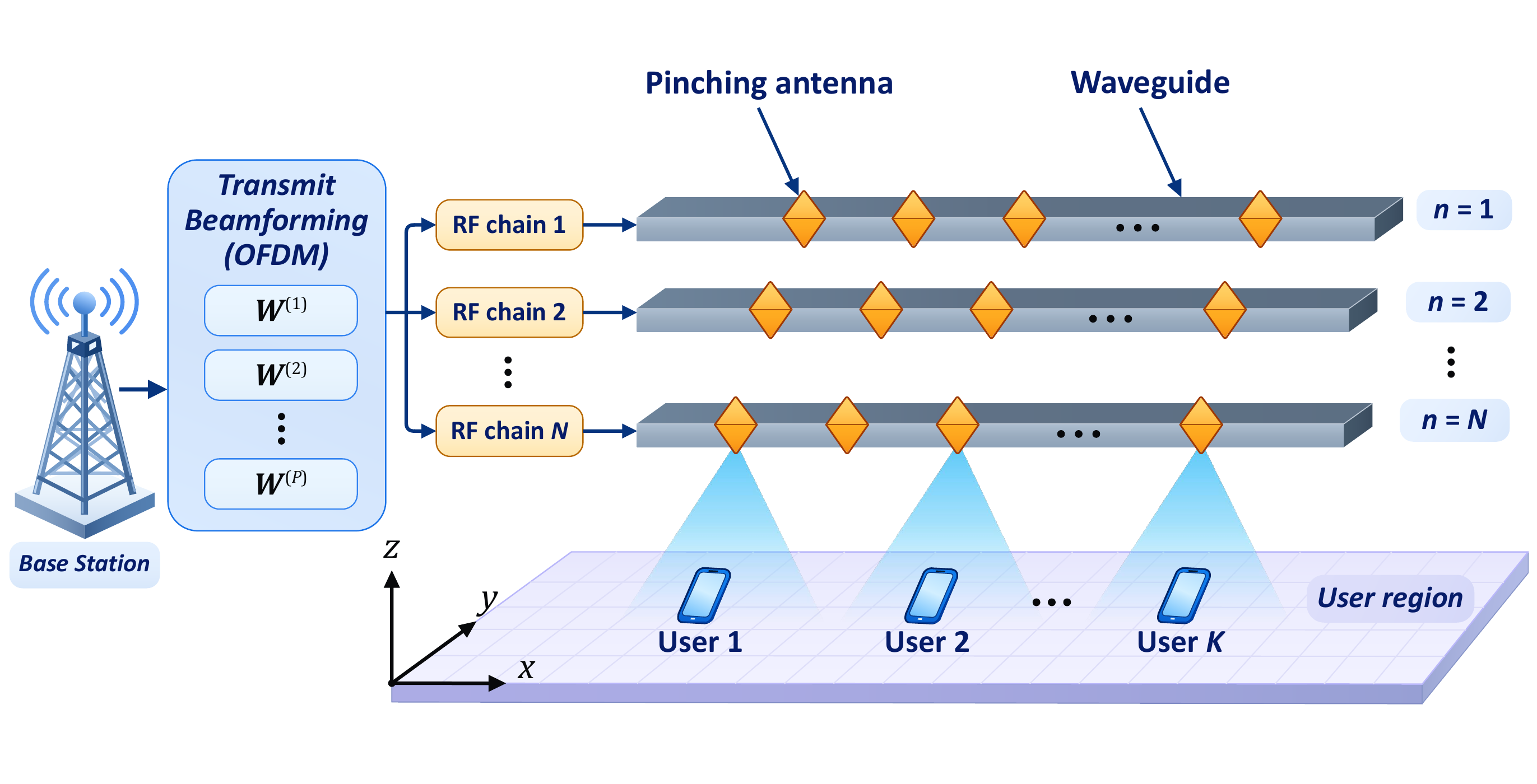}
\caption{Downlink architecture of a multiuser OFDM-PASS.}
\label{fig_pass}
\end{figure}

As shown in Fig. \ref{fig_pass}, we consider a wideband downlink PASS in which a base station (BS) serves $K$ single-antenna users through $N$ parallel waveguides. Each waveguide is connected to a dedicated radio frequency (RF) chain at its feed and accommodates $M$ PAs. The sets of waveguides, PAs on each waveguide, and users are denoted by $\mathcal{I}_N=\{1,\ldots,N\}$, $\mathcal{I}_M=\{1,\ldots,M\}$, and $\mathcal{I}_K=\{1,\ldots,K\}$, respectively.

The waveguides of length $L$ are deployed parallel to the $x$-axis at height $h$, with the feed of waveguide $n$ located at $(0,y_n,h)$. The positions of the $m$-th PA on waveguide $n$ and user $k$ are denoted by $\boldsymbol{\psi}_{m,n}=[x_{m,n},y_n,h]^T$ and $\boldsymbol{\psi}_k=[x_k,y_k,0]^T$, respectively, where $x_{m,n}$ is the adjustable longitudinal coordinate. We collect the PA positions on waveguide $n$ in $\mathbf{x}_n=[x_{1,n},\ldots,x_{M,n}]^T$ and those across all waveguides in $\mathbf{X}=[\mathbf{x}_1,\ldots,\mathbf{x}_N]$. Without loss of generality, the PAs on each waveguide are indexed in ascending order of their longitudinal coordinates within $[0,L]$. A minimum spacing $\Delta_{\min}>0$ is imposed between adjacent PAs to mitigate mutual coupling.

Orthogonal frequency division multiplexing (OFDM) is employed over a bandwidth $B$ with $P$ subcarriers indexed by $p\in\mathcal{I}_P=\{1,\ldots,P\}$. The frequency of subcarrier $p$ is given by $f_p=f_c+(p-(P+1)/2)\Delta f$, where $f_c$ is the center carrier frequency and $\Delta f=B/P$ is the subcarrier spacing. We assume that the cyclic prefix (CP) is sufficiently long to accommodate the effective channel delay spread, and its associated overhead is neglected. Owing to the capability of PA positioning to establish favorable line-of-sight (LoS) links \cite{Ding2025FlexibleAntenna}, we adopt a LoS-dominated channel model and neglect the non-line-of-sight (NLoS) components \cite{Xu2026JointTransmitPASS}. We assume perfect channel state information (CSI) at the BS and refer to \cite{zhou2025channel} for PASS channel estimation.

The channel from a waveguide feed to a user comprises guided propagation along the waveguide and free-space propagation from the PAs. For waveguides with identical cross sections and material properties, the guided propagation coefficient from the feed of waveguide $n$ to its $m$-th PA is given by
\begin{equation}
\label{eq:tf}
T_{m,n}(f)
=e^{-[\alpha_g(f)+j\beta_g(f)]x_{m,n}},
\end{equation}
where $\alpha_g(f)$ and $\beta_g(f)$ denote the field-amplitude attenuation constant (Np/m) and phase constant (rad/m), respectively. For the $\mathrm{TE}_{10}$ mode in a rectangular waveguide,
the phase constant is given by \cite{Collin1991TransverseEM}
\begin{equation}
\label{eq:beta_g}
\beta_g(f)=\frac{2\pi}{c}\sqrt{f^2-f_{\mathrm{cut}}^2},
\end{equation}
where $f_{\mathrm{cut}}=c/(2a)$ is the cutoff frequency,
$a$ is the waveguide width, and $c$ is the speed of light. We assume single-mode $\mathrm{TE}_{10}$ propagation throughout the signal band and require $f_c-B/2>f_{\mathrm{cut}}$ to ensure that the entire band lies above the cutoff frequency.

Assuming isotropic radiation from each PA, the free-space LoS channel from the $m$-th PA on waveguide $n$ to user $k$ is expressed as
\begin{equation}
\label{eq:free_space}
h_{k,m,n}(f)
=
\frac{\eta(f)}{r_{k,m,n}}
e^{-j\frac{2\pi f}{c}r_{k,m,n}},
\end{equation}
where $r_{k,m,n}=\|\boldsymbol{\psi}_{m,n}-\boldsymbol{\psi}_k\|$ is the free-space propagation distance and $\eta(f)=c/(4\pi f)$. Unlike the free-space phase, which varies linearly with frequency, the guided phase exhibits a nonlinear frequency dependence due to waveguide dispersion.

Since the $M$ PAs on waveguide $n$ share the same RF-chain input, the effective channel from feed $n$ to user $k$ on subcarrier $p$ is given by
\begin{equation}
\label{Channel:LoS}
h_{k,n}(\mathbf{X},f_p)
=
\sqrt{\rho}\sum_{m=1}^{M}
T_{m,n}(f_p)h_{k,m,n}(f_p),
\end{equation}
where $\rho=\alpha/M$ specifies equal power weights for the PAs \cite{Wang2025PinchingAntenna}, with $0<\alpha\leq1$ denoting the power allocation efficiency before waveguide attenuation. Accordingly, the channel vector from the $N$ waveguide feeds to user $k$ on subcarrier $p$ is given by
\begin{equation}
\label{eq:channel}
\mathbf{h}_k^H(\mathbf{X},f_p)
=
[h_{k,1}(\mathbf{X},f_p),\ldots,h_{k,N}(\mathbf{X},f_p)]
\in\mathbb{C}^{1\times N}.
\end{equation}

\subsection{Signal Model} 
Let $\mathbf s^{(p)}=[s_1^{(p)},\ldots,s_K^{(p)}]^T \in\mathbb C^K$ denote the data symbol vector on subcarrier $p$, satisfying $\mathbb E[\mathbf s^{(p)}(\mathbf s^{(p)})^H] =\mathbf I_K$. The BS employs a digital beamforming vector $\mathbf w_k^{(p)}\in\mathbb C^N$ for user $k$ on subcarrier $p$.
Then, the received signal is expressed as
\begin{equation}
\label{eq:received_signal}
y_k^{(p)} =\underbrace{
(\mathbf h_k^{(p)})^H\mathbf w_k^{(p)}s_k^{(p)}
}_{\text{Desired signal}} +\underbrace{
\sum_{j\ne k}
(\mathbf h_k^{(p)})^H\mathbf w_j^{(p)}s_j^{(p)}
}_{\text{Inter-user interference}}
+z_k^{(p)},
\end{equation}
where $\mathbf{h}_k^{(p)}=\mathbf{h}_k(\mathbf{X},f_p)$ denotes the channel vector defined in \eqref{eq:channel}, and $z_k^{(p)}\sim\mathcal{CN}(0,\sigma_p^2)$ denotes the additive white Gaussian noise. The noise variance is $\sigma_p^2=N_0\Delta f$, where $N_0$ is the noise power spectral density. Accordingly, the signal-to-interference-plus-noise ratio (SINR) of user $k$ on subcarrier $p$ is given by
\begin{equation}
\label{eq:sinr}
\gamma_k^{(p)}
=
\frac{
\bigl|(\mathbf h_k^{(p)})^H\mathbf w_k^{(p)}\bigr|^2
}{
\sum_{j\ne k}
\bigl|(\mathbf h_k^{(p)})^H\mathbf w_j^{(p)}\bigr|^2
+\sigma_p^2
}.
\end{equation}

Let $\mathbf W^{(p)}
=[\mathbf w_1^{(p)},\ldots,\mathbf w_K^{(p)}]
\in\mathbb C^{N\times K}$ and
$\mathbf W=[\mathbf W^{(1)},\ldots,\mathbf W^{(P)}]
\in\mathbb C^{N\times KP}$ collect the digital beamformers
on subcarrier $p$ and across all subcarriers, respectively.
The rate of user \(k\) on subcarrier \(p\) is \(R_k^{(p)}=\log_2(1+\gamma_k^{(p)})\), then the corresponding sum rate is given by
\begin{equation}
\label{eq:sum_rate}
R_{\mathrm{sum}}(\mathbf X,\mathbf W)
=
\sum_{p=1}^{P}\sum_{k=1}^{K}R_k^{(p)}.
\end{equation}

\section{Phase Misalignment analysis and problem formulation} \label{Sec: problem}
\subsection{Frequency-Dependent Phase Misalignment in PASS} \label{Sec:phase_misalignment}
In PASS, adjusting the PA positions along a waveguide changes the relative phases of the signals arriving at each user. Narrowband systems can exploit this dependence to achieve coherent combining at the operating frequency. However, in wideband systems, the unequal propagation distances of signals from different PAs along the waveguide and through free space lead to different phase variations with frequency. Since the PA positions are shared across all subcarriers, phase alignment achieved at one frequency may not be preserved at other frequencies \cite{Xiao2025FrequencySelective}.

To quantify the resulting combining loss, we consider a given user $k$ and waveguide $n$ and let $x_m=x_{m,n}$ and $r_m=r_{k,m,n}$ for notational simplicity. The magnitude of the channel contribution through the $m$-th PA at frequency $f$ is given by $a_m(f)=\sqrt{\rho}\,\eta(f)e^{-\alpha_g(f)x_m}/r_m$. Taking the first PA as the phase reference, we express the relative phase of the signal from the $m$-th PA as $\phi_m(f)=\beta_g(f)\Delta x_m+2\pi f\Delta r_m/c$, where $\Delta x_m=x_m-x_1$ and $\Delta r_m=r_m-r_1$. We then define the normalized array factor for user $k$ and waveguide $n$ on subcarrier $p$ as
\begin{equation}
\label{eq:normalized_array_factor}
A_{k,n}(\mathbf{X},f_p)
=
\frac{\sum_{m=1}^{M}a_m(f_p)e^{-j\phi_m(f_p)}}
     {\sum_{m=1}^{M}a_m(f_p)}.
\end{equation}
Clearly, $\lvert A_{k,n}(\mathbf{X},f_p)\rvert$ attains its maximum value of unity when the signals from all PAs on waveguide $n$ arrive in phase at user $k$. To determine how the phase terms in \eqref{eq:normalized_array_factor} vary across subcarriers, we take $f_c$ as the reference frequency
and express the phase deviation on subcarrier $p$ as
\begin{equation}
\label{eq:relative_phase_decomposition}
\begin{aligned}
\phi_m(f_p)-\phi_m(f_c)
&=[\beta_g(f_p)-\beta_g(f_c)]\Delta x_m\\
&\quad+\frac{2\pi(f_p-f_c)}{c}\Delta r_m.
\end{aligned}
\end{equation}
From \eqref{eq:relative_phase_decomposition}, we observe that the phase deviation depends on the frequency offset, the PA separation from the reference PA, and the difference in their free-space propagation distances. Hence, even if the PA positions satisfy $\phi_m(f_c)\in 2\pi\mathbb{Z}$ for all $m$, the phase alignment achieved at the center frequency may not be preserved on other subcarriers, leading to potential combining losses.

\begin{figure}[!t]
    \centering
    \includegraphics[width=\linewidth]{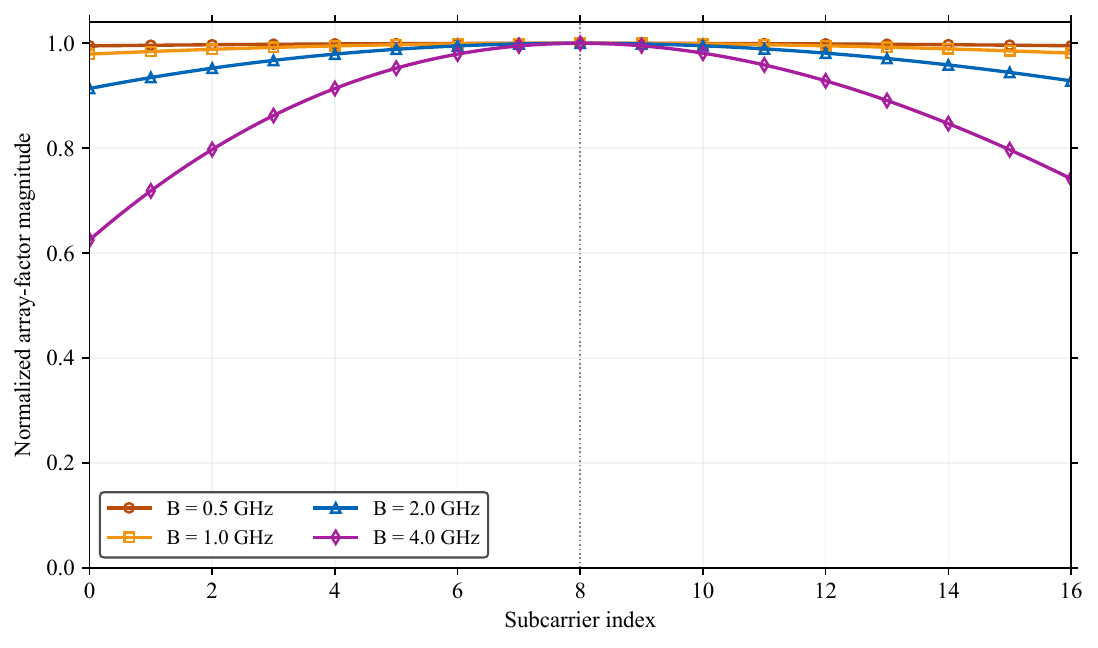}
    \caption{Normalized array-factor magnitude across subcarriers for different bandwidths.}
    \label{fig_array gain}
\end{figure}

We illustrate the effect of bandwidth in Fig.~\ref{fig_array gain} by considering two PAs on a single waveguide serving one user with $f_c=28$ GHz and $f_{\mathrm{cut}}=24$ GHz. Following the two-stage design in \cite{xu2025rate}, we determine the PA positions to reduce free-space path loss and achieve phase alignment at $f_c$, and keep them fixed for all bandwidths. It can be observed that the response remains nearly flat for $B=0.5$ GHz, whereas the normalized magnitude drops to approximately $0.62$ at the lowest-frequency subcarrier for $B=4$ GHz. These observations motivate the design of shared PA positions over the entire frequency band rather than at the center frequency alone.

\subsection{Problem Formulation}
We aim to maximize the sum rate over the entire band by jointly optimizing the shared PA positions and the precoders for individual subcarriers. Accordingly, subject to the total transmit power and PA deployment constraints, the optimization problem is formulated as follows:
\begin{subequations}
\label{Problem:1}
\begin{align}
(\text{P1}):\ \max_{\mathbf X,\mathbf W}\
& R_{\mathrm{sum}}(\mathbf X,\mathbf W)
\\
\mathrm{s.t.}\quad
& \sum_{p=1}^{P}\|\mathbf W^{(p)}\|_F^2
  \le P_{\max}, \label{const:power1}
\\
& 0\le x_{1,n}, x_{M,n}\le L,
  \quad \forall n, \label{const:length}
\\
& x_{m+1,n}-x_{m,n}\ge\Delta_{\min},
  \quad \forall m,n, \label{const:space}
\end{align}
\end{subequations}
where $P_{\max}$ denotes the total transmit power budget at the waveguide feeds across all subcarriers. Constraints \eqref{const:length} and \eqref{const:space} ensure that all PAs are deployed within the waveguide boundaries and that the minimum spacing between adjacent PAs is maintained, respectively.

The joint optimization of precoders and PA positions has been widely investigated for narrowband PASS \cite{Wang2025PinchingAntenna}, \cite{zhao2026pinching}, \cite{xu2026power}, \cite{zhou2026spectral},  \cite{bereyhi2026mimo}, \cite{Sun2026MultiuserBeamforming}, \cite{Xu2026JointTransmitPASS}, \cite{Zhou2026GradientMetaLearning}, \cite{li2026joint}. Owing to the strong coupling between these variables, the resulting optimization problems are generally nonconvex and difficult to solve. However, (P1) presents additional challenges in the wideband case, as the PA positions need to be optimized over the entire band to account for the frequency-dependent phase misalignment discussed in Section \ref{Sec:phase_misalignment}. To tackle this problem, we develop a unified optimization framework in the following section.

\section{Proposed Unified Optimization Framework}\label{Sec:method}
In this section, we develop a RIPMO framework to solve (P1) by exploiting the structure of the transmit power and PA deployment constraints. In particular, we reparameterize the PA positions in terms of the gaps along each waveguide to satisfy the lower position bound and minimum PA spacing by construction. Based on this representation, we construct a product manifold space for jointly optimizing the lifted position variables and the precoders. To handle the remaining inequality constraints, we adopt a primal–dual interior-point method (IPM) and develop a PDRTR algorithm to solve the resulting barrier subproblems.
\subsection{Reparameterization of PA Deployment Constraints}
Since the PAs are indexed in their physical order along each waveguide, their positions can be expressed in terms of the first PA position and the excess spacings between adjacent PAs. This structure enables us to incorporate part of the deployment constraints into a new variable representation through reparameterization \cite{levin2025effect}. In particular, we introduce the following auxiliary matrix for waveguide $n$:
\begin{equation}
\mathbf U_n=
[\mathbf u_{1,n},\ldots,\mathbf u_{M,n}]
\in\mathbb R^{2\times M},
\end{equation}
where $\|\mathbf u_{m,n}\|_2=1$ for all $m$. The first column of $\mathbf U_n$ corresponds to $x_{1,n}$ and the remaining columns correspond to the excess spacings $x_{m,n}-x_{m-1,n}-\Delta_{\min}$ for $m=2,\ldots,M$. Let $\ell=L-(M-1)\Delta_{\min}>0$ denote the remaining waveguide length after accounting for the minimum PA spacing. Since $\mathbf e_1^T\mathbf u_{m,n}\leq 1$ with $\mathbf e_1=[1,0]^T$, each gap can be represented by the nonnegative quantity $\ell(1-\mathbf e_1^T\mathbf u_{m,n})$. Accordingly, the position of the $m$-th PA on waveguide $n$ can be expressed as
\begin{equation}
\label{eq:xgap}
x_{m,n}
=(m-1)\Delta_{\min}
+\ell\sum_{i=1}^{m}
\bigl(1-\mathbf e_1^T\mathbf u_{i,n}\bigr),
\quad \forall m,n,
\end{equation}
It follows from \eqref{eq:xgap} that the lower position bound and minimum spacing constraints are satisfied by construction, leaving only the upper bound $x_{M,n}\leq L$ to be imposed explicitly. To express \eqref{eq:xgap} in matrix form, we introduce the lower-triangular matrix
\begin{equation}
\mathbf C_M=
\begin{bmatrix}
1&0&\cdots&0\\
1&1&\ddots&\vdots\\
\vdots&\ddots&\ddots&0\\
1&\cdots&1&1
\end{bmatrix}
\in\mathbb R^{M\times M}.
\end{equation}
The position vector on waveguide $n$ can thus be expressed as
\begin{align}
\mathbf x_n
=\varphi(\mathbf U_n) =\mathbf b+\ell\mathbf C_M
\bigl(\mathbf1_M-\mathbf U_n^T\mathbf e_1\bigr),
\end{align}
where $\mathbf b=\Delta_{\min}[0,1,\ldots,M-1]^T$ and $\mathbf 1_M$ denotes the all-ones vector of length $M$. With this representation, the remaining deployment constraint on each waveguide can be expressed as
\begin{align}
\label{eq:waveguide_length_constraint}
g_n(\mathbf U_n)
&=L-[\varphi(\mathbf U_n)]_M\nonumber\\
&=\ell\bigl(\mathbf e_1^T\mathbf U_n\mathbf1_M-M+1\bigr)
\ge0,\quad \forall n,
\end{align}
where $[\cdot]_M$ denotes the $M$-th entry of a vector. By collecting the auxiliary matrices for all waveguides in $\mathbf U=[\mathbf U_1,\ldots,\mathbf U_N]\in\mathbb R^{2\times MN}$, we obtain the overall position mapping
\begin{equation}
\mathbf X=\Phi(\mathbf U)
=
[\varphi(\mathbf U_1),\ldots,\varphi(\mathbf U_N)].
\end{equation}
Substituting this position mapping into $(\text{P1})$, we obtain the following equivalent optimization problem:
\begin{subequations}
\label{Problem:2}
\begin{align}
(\text{P2}):\ \max_{\mathbf W,\mathbf U}\ &
R_{\mathrm{sum}}\bigl(\Phi(\mathbf U),\mathbf W\bigr)\\
\mathrm{s.t.}\quad&
\sum_{p=1}^{P}\|\mathbf W^{(p)}\|_F^2
\le P_{\max},\label{Const:power}\\
&\|\mathbf u_{m,n}\|^2=1,
\quad \forall m,n,\label{Const:oblique}\\
&g_n(\mathbf U_n)\ge0,
\quad \forall n. \label{Const:lengthb}
\end{align}
\end{subequations}
It is worth noting that the original PA deployment constraints in $(\text{P1})$ have now been reduced to a set of unit-norm constraints and a single affine inequality for each waveguide in $(\text{P2})$.
\subsection{Construction of the PMS}
Riemannian optimization exploits the geometry of the search domain to preserve its defining constraints throughout the iterations. A Riemannian metric provides the basis for defining gradients and Hessians on this domain, allowing optimization methods developed in Euclidean space to be extended to manifolds. This geometric description extends to multiple variables by combining their individual manifold domains into a PMS with the corresponding product metric \cite{boumal2023introduction}.

In $\text{(P2)}$, constraints \eqref{Const:power} and \eqref{Const:oblique} impose distinct geometric structures on the precoding and auxiliary position variables. Since uniformly scaling up the precoders cannot decrease the SINR of any user on any subcarrier, an optimum can be attained at full transmit power, allowing the power constraint to be imposed as \(\sum_{p=1}^{P}\|\mathbf W^{(p)}\|_F^2=P_{\max}\). Accordingly, the precoding matrix \(\mathbf W\) lies on a complex sphere manifold (CSM). Moreover, the preceding unit-circle lift places \(\mathbf U\) on an oblique manifold, which is a standard Riemannian manifold formed by the product of unit circles. The PMS formed by these two manifolds provides a common search space for jointly optimizing \(\mathbf W\) and \(\mathbf U\), accounting for their coupling through the position-dependent channels.

Specifically, the full-power precoding matrices form the CSM
\begin{equation}
\mathcal M_W
=
\left\{
\mathbf W\in\mathbb C^{N\times KP}
\;\middle|\;
\|\mathbf W\|_F^2=P_{\max}
\right\}.
\end{equation}
Unlike the single norm constraint on \(\mathbf W\), the unit-circle lift constrains each column of \(\mathbf U\) separately. The auxiliary position variables therefore lie on the oblique manifold
\begin{equation}
\mathcal M_U
=
\left\{
\mathbf U\in\mathbb R^{2\times MN}
\;\middle|\;
\|\mathbf u_{m,n}\|^2=1,\ \forall m,n
\right\}.
\end{equation}
Since these norm constraints act separately on the two variables, the PMS can be expressed as
\begin{equation}
\mathcal M
=
\left\{
\mathbf{Q}=(\mathbf W,\mathbf U)
\;\middle|\;
\mathbf W\in\mathcal M_W,\;
\mathbf U\in\mathcal M_U
\right\}.
\end{equation}
At a point \(\mathbf{Q}\in\mathcal M\), the tangent space provides a local linear description of variations in both variables. Linearizing the total-power constraint gives an orthogonality condition between \(\mathbf W\) and its tangent component, while the unit-circle constraints require each tangent column to be orthogonal to the corresponding column of \(\mathbf U\). The joint tangent space is therefore
\begin{equation}
\begin{aligned}
T_\mathbf{Q}\mathcal M
=\Bigl\{
\boldsymbol{\xi}=(\boldsymbol{\xi}_W,\boldsymbol{\xi}_U)
\;\Bigm|\;&
\Re\!\left\{\operatorname{tr}
(\mathbf W^H\boldsymbol{\xi}_W)\right\}=0,\\
&
\operatorname{diag}
(\mathbf U^T\boldsymbol{\xi}_U)=\mathbf0
\Bigr\},
\end{aligned}
\end{equation}
where \(\boldsymbol{\xi}_W\in\mathbb C^{N\times KP}\) and \(\boldsymbol{\xi}_U\in\mathbb R^{2\times MN}\). The lengths and angles of tangent vectors are specified by a Riemannian metric \cite{boumal2023introduction}. For the CSM, we use the real part of the complex Frobenius inner product, while the oblique manifold inherits the usual Frobenius inner product from its real ambient matrix space. For tangent vectors \(\boldsymbol{\xi}\) and \(\boldsymbol{\zeta}=(\boldsymbol{\zeta}_W,\boldsymbol{\zeta}_U)\) in \(T_\mathbf{Q}\mathcal M\), these inner products give the product metric
\begin{equation}
\langle\boldsymbol{\xi},\boldsymbol{\zeta}\rangle_\mathbf{Q}=
\Re\!\left\{
\operatorname{tr}
\bigl(\boldsymbol{\xi}_W^H\boldsymbol{\zeta}_W\bigr)
\right\}+
\operatorname{tr}
\bigl(\boldsymbol{\xi}_U^T\boldsymbol{\zeta}_U\bigr),
\end{equation}
with the induced norm \(\|\boldsymbol{\xi}\|_\mathbf{Q}=\sqrt{\langle\boldsymbol{\xi},\boldsymbol{\xi}\rangle_\mathbf{Q}}\).
\subsection{Problem Reformulation}
With the norm constraints incorporated into the PMS \(\mathcal M\), (P2) can be written as
\begin{subequations}
\label{Problem:3}
\begin{align}
(\text{P3}):\
\min_{\mathbf{Q}\in\mathcal M}\ &
f(\mathbf{Q})=-R_{\mathrm{sum}}\bigl(\Phi(\mathbf U),\mathbf W\bigr)\\
\mathrm{s.t.}\quad&
g_n(\mathbf{Q})\ge0,\quad \forall n. \label{Const:lengthc}
\end{align}
\end{subequations}
In (P3), $\mathbf{Q}$ lies on the product manifold $\mathcal{M}$, and $f(\mathbf{Q})$ and $g_n(\mathbf Q)$ are functions from $\mathcal{M}$ to $\mathbb R$ that are twice continuously differentiable. However, the remaining length inequalities require further consideration, since preserving the manifold structure alone does not ensure their satisfaction. An interior point approach can incorporate these inequalities through smooth barrier subproblems while retaining the underlying PMS geometry. Thus, we adopt an IPM \cite{forsgren2002interior} formulated on \(\mathcal M\) through its Riemannian extension \cite{obara2026primal} to address this problem.

By incorporating the remaining constraint \eqref{Const:lengthc} into the objective function through a logarithmic barrier, we obtain the following barrier subproblem
\begin{equation}
\label{Problem:4}
(\text{P4}):\ \min_{\mathbf{Q}\in\mathcal M}\
F_\mu(\mathbf{Q})
=
f(\mathbf{Q})-\mu\sum_{n=1}^{N}\log g_n(\mathbf{Q}),
\end{equation}
where $\mu>0$ is the barrier parameter. An important feature of \(F_\mu(\mathbf{Q})\) is that it retains the smoothness of \(f\) and \(g_n\) wherever \(g_n(\mathbf{Q})>0\) for all \(n\). For small $\mu$, it behaves like \(f(\mathbf{Q})\) except near the length boundaries, motivating the solution of a sequence of barrier subproblems with \(\mu\to0\).

For each \(\mu>0\), a local minimizer of (P4) must satisfy the first-order optimality condition
\begin{equation}
\operatorname{grad}F_\mu(\mathbf{Q})
=
\operatorname{grad}f(\mathbf{Q})
-
\sum_{n=1}^{N}
\frac{\mu}{g_n(\mathbf{Q})}
\operatorname{grad} g_n(\mathbf{Q})
=0,
\end{equation}
where \(\operatorname{grad}\) denotes the Riemannian gradient on \(\mathcal M\). At a stationary point, the positive coefficients \(\mu/g_n(\mathbf{Q})\) can be interpreted as multipliers associated with the length inequalities. Since both the barrier solution and its associated multipliers vary with $\mu$, we adopt a primal--dual formulation to update them jointly. To express their joint optimality conditions, we introduce \(\boldsymbol{\lambda}=[\lambda_1,\ldots,\lambda_N]^T\) and the Lagrangian
\begin{equation}
\mathcal L(\mathbf{Q},\boldsymbol{\lambda})
=
f(\mathbf{Q})-\sum_{n=1}^{N}\lambda_n g_n(\mathbf{Q}).
\end{equation}
With \(\lambda_n=\mu/g_n(\mathbf{Q})\), barrier stationarity becomes \(\operatorname{grad}_\mathbf{Q}\mathcal L(\mathbf{Q},\boldsymbol{\lambda})=0\), while the multiplier relation gives \(\lambda_n g_n(\mathbf{Q})=\mu\). These relations lead to the Riemannian barrier KKT system developed in \cite{obara2026primal},
\begin{equation}
\label{eq:barrier_kkt}
\Psi(\mathbf{Q},\boldsymbol{\lambda};\mu)
=
\begin{bmatrix}
\operatorname{grad}_\mathbf{Q}\mathcal L(\mathbf{Q},\boldsymbol{\lambda})\\
\operatorname{Diag}(\boldsymbol{\lambda})\mathbf g(\mathbf{Q})
-\mu\mathbf1_N
\end{bmatrix}
=0,
\end{equation}
with \(g_n(\mathbf{Q})>0\) and \(\lambda_n>0\) for all \(n\), where \(\mathbf g(\mathbf{Q})=[g_1(\mathbf{Q}),\ldots,g_N(\mathbf{Q})]^T\) and \(\mathbf1_N\) is the all-ones vector. Thus, the system characterizes the stationary points of (P4), and its residual measures how accurately these conditions are satisfied.

Although (P4) provides a smooth barrier formulation for the joint sum-rate design, it remains nonconvex on \(\mathcal M\) and thus difficult to solve. Moreover, choosing \(\mu\) and the corresponding subproblem accuracy is nontrivial, as their adjustment needs to be coordinated across successive subproblems. 

\subsection{Joint Optimization via RIPMO} \label{sec:ripmo}
To efficiently tackle the remaining difficulties, we propose a PDRTR method to approximately solve the nonconvex barrier subproblem (P4) at a fixed $\mu$ by minimizing a quadratic model within a trust region. The outer IPM iteration progressively reduces $\mu$ and tightens the inner stopping tolerances to approach a stationary point of the constrained problem. The key steps are described below.
\subsubsection{Obtain the Riemannian gradient}
To obtain the Riemannian gradient of the objective in (P4), we first derive its corresponding Euclidean gradient. We begin with the rate objective \(f(\mathbf Q)\), whose Euclidean gradients with respect to \(\mathbf W\) and \(\mathbf U\) are given by
\begin{equation}
\nabla_{\mathbf W}f(\mathbf Q)=
-2\sum_{p=1}^{P}\sum_{k=1}^{K}
\frac{\partial R_k^{(p)}\bigl(\Phi(\mathbf U),\mathbf W\bigr)}
{\partial\mathbf W^*},\\
\end{equation}
and 
\begin{equation}
\nabla_{\mathbf U}f(\mathbf Q)=
-\sum_{p=1}^{P}\sum_{k=1}^{K}
\frac{\partial R_k^{(p)}\bigl(\Phi(\mathbf U),\mathbf W\bigr)}
{\partial\mathbf U}.
\end{equation}
respectively. Since the length constraints depend only on \(\mathbf U\), \(\nabla_{\mathbf W}g_n(\mathbf Q)=0\) and \(\nabla_{\mathbf U}g_n(\mathbf Q)=\partial g_n(\mathbf Q)/\partial\mathbf U\). The detailed derivations of the partial derivatives are provided in Appendix \ref{app:A}. It follows that \(\nabla_{\mathbf W}F_\mu(\mathbf Q)=\nabla_{\mathbf W}f(\mathbf Q)\), while
\begin{equation}
\nabla_{\mathbf U}F_\mu(\mathbf Q)
=
\nabla_{\mathbf U}f(\mathbf Q)
-
\sum_{n=1}^{N}
\frac{\mu}{g_n(\mathbf Q)}
\nabla_{\mathbf U}g_n(\mathbf Q).   
\end{equation}
These components give the joint Euclidean gradient
\begin{equation}
\label{eq:euclidean_grad}
\nabla F(\mathbf Q,\mu)
=
\bigl[
\nabla_{\mathbf W}F_\mu(\mathbf Q),
\nabla_{\mathbf U}F_\mu(\mathbf Q)
\bigr].
\end{equation}
A natural first-order approach to solving $(\text{P1})$ is projected gradient ascent (PGA) \cite{zhang2026multiwaveguide}, \cite{xu2026pinching}, in which the precoders and PA positions are updated along the Euclidean gradient directions and subsequently projected onto their respective feasible sets. In the proposed framework, we instead exploit the underlying manifold structure to construct the joint search direction within the tangent space. To this end, we project the Euclidean gradient in \eqref{eq:euclidean_grad} orthogonally onto $T_{\mathbf Q}\mathcal M$, yielding the Riemannian gradient with components given by
\begin{equation}
\begin{aligned}
\operatorname{grad}_{\mathbf W}F_\mu(\mathbf Q)
&=
\nabla_{\mathbf W}F_\mu(\mathbf Q)\\
&\quad-
\frac{
\Re\{\operatorname{tr}(
\mathbf W^H\nabla_{\mathbf W}F_\mu(\mathbf Q))\}
}{P_{\max}}\mathbf W,
\end{aligned}
\end{equation}
and
\begin{equation}
\begin{aligned}
\operatorname{grad}_{\mathbf U}F_\mu(\mathbf Q)
&=
\nabla_{\mathbf U}F_\mu(\mathbf Q)\\
&\quad-
\mathbf U\operatorname{Diag}\bigl(
\operatorname{diag}(
\mathbf U^T\nabla_{\mathbf U}F_\mu(\mathbf Q))
\bigr).
\end{aligned}
\end{equation}
Hence, the joint Riemannian gradient is
\begin{equation}
\label{eq:riemannian_gradient}
\operatorname{grad}F_\mu(\mathbf Q)
=
\bigl[
\operatorname{grad}_{\mathbf W}F_\mu(\mathbf Q),
\operatorname{grad}_{\mathbf U}F_\mu(\mathbf Q)
\bigr].
\end{equation}
\subsubsection{Construct the Primal–Dual Trust-Region Model}
The Riemannian gradient derived above can be utilized to obtain a descent direction for (P4), with a line search strategy selecting the step length \cite{boumal2023introduction}. For this nonconvex problem, second-order methods can provide more effective search directions by exploiting curvature information from the Hessian in addition to the gradient. To compute the second-order update of \(\mathbf Q\) and \(\boldsymbol{\lambda}\) jointly, we linearize the barrier KKT system at the current iterate, yielding the primal–dual Newton equations. However, the resulting Newton direction may not be a descent direction for \(F_\mu(\mathbf Q)\), so modifications to the Newton system or the search direction may be needed before applying a descent line search \cite{forsgren2002interior}. Thus, We determine the trial step by minimizing the possibly indefinite quadratic model within a trust region, without requiring the Newton direction itself to be a descent direction.

By linearizing the barrier KKT system at \((\mathbf Q,\boldsymbol{\lambda})\), we can obtain the following primal–dual Newton equations
\begin{equation}
\label{eq:primal-dual}
\begin{pmatrix}
\operatorname{Hess}_{\mathbf Q}\mathcal L(\mathbf Q,\boldsymbol{\lambda})
&
-\mathcal J_{\mathbf Q}^{\dagger}
\\[2pt]
\operatorname{Diag}(\boldsymbol{\lambda})\mathcal J_{\mathbf Q}
&
\operatorname{Diag}(\mathbf g(\mathbf Q))
\end{pmatrix}
\begin{pmatrix}
\boldsymbol{\xi}\\
\delta\boldsymbol{\lambda}
\end{pmatrix}
=
-\Psi(\mathbf Q,\boldsymbol{\lambda};\mu),
\end{equation}
where \(\boldsymbol{\xi}\in T_{\mathbf Q}\mathcal M\) and \(\delta\boldsymbol{\lambda}\in\mathbb R^N\) are the primal and dual increments, respectively. Here, \(\operatorname{Hess}_{\mathbf Q}\mathcal L\) denotes the Riemannian Hessian of the Lagrangian, while the constraint Jacobian satisfies \((\mathcal J_{\mathbf Q}[\boldsymbol{\xi}])_n=\langle\operatorname{grad}g_n(\mathbf Q),\boldsymbol{\xi}\rangle_{\mathbf Q}\) for \(n=1,\ldots,N\), and \(\dagger\) denotes its adjoint under the specified inner products. To construct the local quadratic model, we eliminate the dual increment through the complementarity block of \eqref{eq:primal-dual}, yielding the reduced Newton equation \(\mathcal H[\boldsymbol{\xi}]=-\operatorname{grad}F_\mu(\mathbf Q)\), where
\begin{equation}
\label{eq:pd_operator}
\mathcal H
={}\operatorname{Hess}_{\mathbf Q}
\mathcal L(\mathbf Q,\boldsymbol{\lambda})+\mathcal J_{\mathbf Q}^{\dagger}
\operatorname{Diag}(\boldsymbol{\lambda})
\operatorname{Diag}(\mathbf g(\mathbf Q))^{-1}
\mathcal J_{\mathbf Q},
\end{equation}
and
\begin{equation}
\operatorname{grad}F_\mu(\mathbf Q)
=
\operatorname{grad}f(\mathbf Q)
-\mu\mathcal J_{\mathbf Q}^{\dagger}
\left[
\operatorname{Diag}(\mathbf g(\mathbf Q))^{-1}\mathbf1_N
\right].
\end{equation}
The reduced Newton equation defines the stationary points of a local quadratic model, which we minimize within a trust region to determine the primal trial step \cite{obara2026primal},
\begin{subequations}
\begin{align}
(\text{P5}):\ \min_{\boldsymbol{\xi}\in T_{\mathbf Q}\mathcal M}\
&m_\mu(\boldsymbol{\xi})=
\left\langle
\operatorname{grad}F_\mu(\mathbf Q),\boldsymbol{\xi}
\right\rangle_{\mathbf Q}
+\frac12
\left\langle
\boldsymbol{\xi},\mathcal H[\boldsymbol{\xi}]
\right\rangle_{\mathbf Q}\\
\mathrm{s.t.}\quad
&\|\boldsymbol{\xi}\|_{\mathbf Q}\le\Delta,
\end{align}
\end{subequations}
where \(\Delta>0\) is the trust-region radius.
\subsubsection{Obtain the Trial Step via tCG}
Solving the trust-region subproblem exactly can involve costly spectral computations or matrix factorizations as the joint design dimension increases. Moreover, a highly accurate solution of each local subproblem may not provide a corresponding benefit to the overall iteration \cite{conn2000primal}. Indeed, an exact subproblem solution is not required for convergence, provided that the computed step achieves at least a fixed fraction of the Cauchy decrease \cite{absil2007trust}. For the quadratic model above, \(\mathcal H\) can be applied directly to tangent directions, allowing the step to be computed iteratively without a full matrix factorization. We therefore utilize the truncated conjugate-gradient (tCG) method \cite{absil2007trust}, \cite{steihaug1983conjugate} to approximately solve the trust-region subproblem, obtaining a trial step in \(T_{\mathbf Q}\mathcal M\) that achieves the required model decrease.

\textbf{Algorithm} \ref{alg:tcg} presents the tCG algorithm for approximately solving (P5) through conjugate-gradient iterations in \(T_{\mathbf Q}\mathcal M\). If nonpositive curvature is detected or a CG update reaches the trust-region boundary, tCG returns a boundary step of the form \(\boldsymbol{\xi}^{j}+\tau\mathbf d^{j}\). The parameter \(\tau\) is therefore determined by \(\|\boldsymbol{\xi}^{j}+\tau\mathbf d^{j}\|_{\mathbf Q}=\Delta\), whose positive root is
\begin{equation}
\tau=
\frac{
-\langle\boldsymbol{\xi}^{j},\mathbf d^{j}\rangle_{\mathbf Q}
+\sqrt{
\langle\boldsymbol{\xi}^{j},\mathbf d^{j}\rangle_{\mathbf Q}^{2}
+\|\mathbf d^{j}\|_{\mathbf Q}^{2}
\bigl(\Delta^{2}-\|\boldsymbol{\xi}^{j}\|_{\mathbf Q}^{2}\bigr)
}
}{
\|\mathbf d^{j}\|_{\mathbf Q}^{2}
}.
\end{equation}
When no truncation occurs, the iterations continue until the residual of the reduced Newton equation satisfies the stopping criterion \cite{absil2007trust}
\begin{equation}
\|\mathbf r^{j}\|_{\mathbf Q}
\le \varepsilon_{\mathrm{CG}}
=
\|\mathbf r^{0}\|_{\mathbf Q}
\min\!\left\{\kappa,\|\mathbf r^{0}\|_{\mathbf Q}^{\theta}\right\},
\end{equation}
where \(0<\kappa<1\) and \(\theta>0\) control the required residual reduction. 

\begin{algorithm}[t]
\caption{tCG for the trust-region subproblem (P5)}
\label{alg:tcg}
\begin{algorithmic}[1]
\Statex \textbf{Initialize:}
$\boldsymbol{\xi}=\boldsymbol{\xi}^{0}=0$,
$\mathbf r^{0}=\operatorname{grad}F_\mu(\mathbf Q)$,
and $\mathbf d^{0}=-\mathbf r^{0}$.

\For{$j=0,1,\ldots$}
    \If{$\langle\mathbf d^{j},
    \mathcal H[\mathbf d^{j}]\rangle_{\mathbf Q}\le0$}
        \State \parbox[t]{%
        \dimexpr\linewidth-\algorithmicindent-\algorithmicindent\relax}{%
        Choose $\tau$ to minimize
        $m_\mu(\boldsymbol{\xi}^{j}+\tau\mathbf d^{j})$
        subject to
        $\|\boldsymbol{\xi}^{j}+\tau\mathbf d^{j}\|_{\mathbf Q}
        =\Delta$.}
        \State Set
        $\boldsymbol{\xi}=\boldsymbol{\xi}^{j}+\tau\mathbf d^{j}$
        and \textbf{break}.
    \EndIf

    \State Set
    $\alpha_j=\|\mathbf r^{j}\|_{\mathbf Q}^{2}
/\langle\mathbf d^{j},\mathcal H[\mathbf d^{j}]
\rangle_{\mathbf Q}$.
    \State Set
    $\boldsymbol{\xi}^{j+1}
    =\boldsymbol{\xi}^{j}+\alpha_j\mathbf d^{j}$.

    \If{$\|\boldsymbol{\xi}^{j+1}\|_{\mathbf Q}\ge\Delta$}
        \State Compute $\tau\ge0$ such that
        $\|\boldsymbol{\xi}^{j}+\tau\mathbf d^{j}\|_{\mathbf Q}
        =\Delta$.
        \State Set
        $\boldsymbol{\xi}=\boldsymbol{\xi}^{j}+\tau\mathbf d^{j}$
        and \textbf{break}.
    \EndIf

    \State Update
    $\mathbf r^{j+1}
    =\mathbf r^{j}+\alpha_j\mathcal H[\mathbf d^{j}]$
    and $\boldsymbol{\xi}=\boldsymbol{\xi}^{j+1}$.
    \If{$\|\mathbf r^{j+1}\|_{\mathbf Q}
    \le\varepsilon_{\mathrm{CG}}$}
        \State \textbf{break}.
    \EndIf

    \State Set
    $\beta_{j+1}
    =\|\mathbf r^{j+1}\|_{\mathbf Q}^{2}
/\|\mathbf r^{j}\|_{\mathbf Q}^{2}$.
    \State Update
    $\mathbf d^{j+1}
    =-\mathbf r^{j+1}+\beta_{j+1}\mathbf d^{j}$.
\EndFor
\Statex \textbf{Output:} $\boldsymbol{\xi}$.
\end{algorithmic}
\end{algorithm}
\subsubsection{Evaluate the Trial Step}
The step obtained by tCG reduces the objective of (P5), but the predicted improvement may not be realized in \(F_\mu\). Thus, we determine step acceptance by comparing the actual reduction in \(F_\mu\) with that predicted by \(m_\mu\). This comparison requires a trial point on \(\mathcal M\), whereas adding the tangent step \(\boldsymbol{\xi}\) directly to \(\mathbf Q\) may violate the norm constraints. Accordingly, we construct \(\mathbf Q_{\mathrm{trial}}=\mathcal R_{\mathbf Q}(\boldsymbol{\xi})\) using the retraction
\begin{equation}
\label{eq:retraction}
\mathcal R_{\mathbf Q}(\boldsymbol{\xi})
=
\left(
\sqrt{P_{\max}}\,
\frac{\mathbf W+\boldsymbol{\xi}_W}
{\|\mathbf W+\boldsymbol{\xi}_W\|_F},
\;
(\mathbf U+\boldsymbol{\xi}_U)\mathbf D^{-1}
\right),
\end{equation}
where \(\mathbf D\in\mathbb R^{MN\times MN}\) is diagonal, with its diagonal entries equal to the Euclidean norms of the corresponding columns of \(\mathbf U+\boldsymbol{\xi}_U\).

However, the trust-region bound does not guarantee positive length slacks at \(\mathbf Q_{\mathrm{trial}}\), and the logarithmic barrier is undefined if any slack is nonpositive. We therefore evaluate \(F_\mu(\mathbf Q_{\mathrm{trial}})\) only when \(g_n(\mathbf Q_{\mathrm{trial}})>0\) for all \(n\). Otherwise, we shrink the trust-region radius and recompute the step until a strictly feasible trial point is obtained. For this trial point, the fraction of the predicted improvement realized in \(F_\mu\) is measured by the reduction ratio \cite{obara2026primal} 
\begin{equation}
\label{eq:reduction_ratio}
\varrho=
\frac{F_\mu(\mathbf Q)-F_\mu(\mathbf Q_{\mathrm{trial}})}
{m_\mu(\mathbf0)-m_\mu(\boldsymbol{\xi})}.
\end{equation}
It is clear that a ratio close to unity indicates good agreement between the model prediction and the actual reduction, whereas a small ratio suggests that the model overestimates the improvement. Accordingly, the trust-region radius is updated as
\begin{equation}
\label{eq:radius_update}
\Delta^{+}=
\begin{cases}
\dfrac14\Delta,
& \varrho<\dfrac14,\\[2pt]
\min(2\Delta,\Delta_{\max}),
& \varrho\ge\dfrac34
\ \text{and}\ 
\|\boldsymbol{\xi}\|_{\mathbf Q}=\Delta,\\[2pt]
\Delta,
& \text{otherwise},
\end{cases} 
\end{equation}
where \(\Delta_{\max}>0\) is the predefined maximum trust-region radius. The trial point \(\mathbf Q_{\mathrm{trial}}\) is then accepted only if its actual decrease exceeds a predefined fraction \(\rho'\in(0,1/4)\) of the predicted reduction. The next iterate is therefore given by
\begin{equation}
\label{eq:primal_update}
\mathbf Q^{+}
=
\begin{cases}
\mathbf Q_{\mathrm{trial}}, & \varrho>\rho',\\
\mathbf Q, & \text{otherwise}.
\end{cases}
\end{equation}

\subsubsection{Update the Lagrange Multipliers}
\begin{algorithm}[t]
\caption{The proposed PDRTR algorithm for (P4)}
\label{alg:pdrtr}
\begin{algorithmic}[1]
\Statex \textbf{Initialize:}
$\mathbf Q=\mathbf Q_0\in\mathcal M$
with $g_n(\mathbf Q_0)>0$ for all $n\in\mathcal I_N$,
$\boldsymbol{\lambda}=\boldsymbol{\lambda}^0>\mathbf0$,
$\Delta=\Delta^0>0$,
$\mu>0$, $\varepsilon_{\mathcal L},\varepsilon_C>0$,
and $\gamma\in(0,1)$.
\For{$\ell=0,1,\ldots$}
    \State Compute $\operatorname{grad}F_\mu(\mathbf Q)$
    and $\mathcal H$ using
    \eqref{eq:riemannian_gradient}
    and \eqref{eq:pd_operator}.
    \State Obtain $\boldsymbol{\xi}$ using \textbf{Algorithm} \ref{alg:tcg}
    and $\delta\boldsymbol{\lambda}$ using
    \eqref{eq:dual_direction}.
    \State Set $\mathbf Q_{\mathrm{trial}}
    =\mathcal R_{\mathbf Q}(\boldsymbol{\xi})$
    using \eqref{eq:retraction} and
    $\boldsymbol{\lambda}_{\mathrm{trial}}
    =\boldsymbol{\lambda}+\delta\boldsymbol{\lambda}$.
    \If{$g_n(\mathbf Q_{\mathrm{trial}})\le0$
    for some $n$}
        \State Set
        $\Delta=\gamma\|\boldsymbol{\xi}\|_{\mathbf Q}$
        and \textbf{continue}.
    \EndIf
    \State Evaluate $r_{\mathcal L}^{\mathrm{trial}}$
    and $r_C^{\mathrm{trial}}$
    using \eqref{eq:pd_residuals}.
    \If{$\boldsymbol{\lambda}_{\mathrm{trial}}>\mathbf0$
    \textbf{and}
    $r_{\mathcal L}^{\mathrm{trial}}
    \le\varepsilon_{\mathcal L}$
    \textbf{and}
    $r_C^{\mathrm{trial}}\le\varepsilon_C$}
        \State Set
        $(\mathbf Q,\boldsymbol{\lambda})
        =(\mathbf Q_{\mathrm{trial}},
        \boldsymbol{\lambda}_{\mathrm{trial}})$
        and \textbf{break}.
    \EndIf
    \State Compute $\varrho$ using
    \eqref{eq:reduction_ratio} and update $\Delta$
    using \eqref{eq:radius_update}.
    \State Update $\mathbf Q$ and
    $\boldsymbol{\lambda}$ using
    \eqref{eq:primal_update}
    and \eqref{eq:dual_update}.
\EndFor
\Statex \textbf{Output:}
$\mathbf Q$, $\boldsymbol{\lambda}$, and $\Delta$.
\end{algorithmic}
\end{algorithm}
Since the barrier KKT conditions depend jointly on \(\mathbf Q\) and \(\boldsymbol{\lambda}\), the accepted primal step is accompanied by a multiplier update. Based on the computed primal step \(\boldsymbol{\xi}\), the corresponding dual direction is recovered from \eqref{eq:primal-dual} as 
\begin{equation}
\label{eq:dual_direction}
\delta\boldsymbol{\lambda}
=
-\boldsymbol{\lambda}
+
\operatorname{Diag}(\mathbf g(\mathbf Q))^{-1}
\left[
\mu\mathbf1_N
-
\operatorname{Diag}(\boldsymbol{\lambda})
\mathcal J_{\mathbf Q}[\boldsymbol{\xi}]
\right].
\end{equation}
However, directly applying  \(\boldsymbol{\lambda}+\delta\boldsymbol{\lambda}\) may produce nonpositive multipliers. Therefore, we safeguard the update through componentwise clipping, using the intervals proposed in \cite{conn2000primal}. Specifically, each candidate multiplier is restricted to the positive interval \([\lambda_n^{\min},\lambda_n^{\max}]\), where 
\begin{equation}
\lambda_n^{\min}=
c_{\mathrm l}\min\left\{
1,\lambda_n,\frac{\mu}{g_n(\mathbf Q_{\mathrm{trial}})}
\right\},
\end{equation}
and
\begin{equation}
\lambda_n^{\max}=
\max\left\{
c_{\mathrm u},\lambda_n,
\frac{c_{\mathrm u}}{\mu},
\frac{c_{\mathrm u}}{g_n(\mathbf Q_{\mathrm{trial}})}
\right\},
\end{equation}
with \(0<c_{\mathrm l}<1<c_{\mathrm u}\). Upon acceptance of the primal trial point, the candidate multipliers are clipped to these intervals. Otherwise, the current multipliers are retained. The resulting update is
\begin{equation}
\label{eq:dual_update}
\lambda_n^{+}
=
\begin{cases}
\min\left\{
\lambda_n^{\max},
\max\{\lambda_n^{\min},\lambda_n+\delta\lambda_n\}
\right\},
& \varrho>\rho',\\
\lambda_n,
& \text{otherwise}.
\end{cases}
\end{equation}
The complete PDRTR algorithm for solving (P4) is summarized in \textbf{Algorithm} \ref{alg:pdrtr}. For brevity, we denote the norms of the two components of \eqref{eq:barrier_kkt} by
\begin{subequations}
\label{eq:pd_residuals}
\begin{align}
r_{\mathcal L}(\mathbf Q,\boldsymbol{\lambda})
&=
\left\|
\operatorname{grad}_{\mathbf Q}
\mathcal L(\mathbf Q,\boldsymbol{\lambda})
\right\|_{\mathbf Q},\\
r_C(\mathbf Q,\boldsymbol{\lambda};\mu)
&=
\left\|
\operatorname{Diag}(\boldsymbol{\lambda})\mathbf g(\mathbf Q)
-\mu\mathbf1_N
\right\|.
\end{align}
\end{subequations}

\subsubsection{Update the Barrier Parameter and Tolerances}
After obtaining an approximate solution of (P4) using the proposed PDRTR method, updating \(\mu\) appropriately is important to find a favorable solution of (P3). A large \(\mu\) may cause the barrier term to dominate the sum-rate objective, whereas a very small \(\mu\) may lead to ill-conditioning near the constraint boundary. To address this tradeoff, we progressively reduce \(\mu\) in an outer IPM iteration \cite{obara2026primal}. Specifically, once \textbf{Algorithm} \ref{alg:pdrtr} returns a point satisfying \(r_{\mathcal L}\le\varepsilon_{\mathcal L}\) and \(r_C\le\varepsilon_C\), we set \(\mu=\theta_\mu\mu^\nu\), where \(\theta_\mu\in(0,1)\) and \(\nu\ge1\) are the reduction factor and update exponent, respectively. To improve the solution accuracy, we also tighten the stopping tolerances of \textbf{Algorithm} \ref{alg:pdrtr} by setting \(\varepsilon_{\mathcal L}=c_{\mathcal L}\mu\) and \(\varepsilon_C=c_C\mu\) using the updated \(\mu\), where \(c_{\mathcal L},c_C>0\) are fixed constants. \textbf{Algorithm} \ref{alg:ripmo} summarizes the overall RIPMO framework, which combines \textbf{Algorithm} \ref{alg:pdrtr} with these parameter updates.

\begin{algorithm}[t]
\caption{The proposed RIPMO for (P3)}
\label{alg:ripmo}
\begin{algorithmic}[1]
\Statex \textbf{Initialize:}
$\mathbf Q=\mathbf Q^0\in\mathcal M$,
$\boldsymbol{\lambda}=\boldsymbol{\lambda}^0>\mathbf0$,
$\mu\in(0,1)$, $\Delta=\Delta^0>0$,
$\Delta_{\min}^{\mathrm{init}}\in(0,\Delta_{\max}]$,
and $\varepsilon>0$.
\For{$t=0,1,\ldots$}
    \State Set
    $\varepsilon_{\mathcal L}=c_{\mathcal L}\mu$
    and $\varepsilon_C=c_C\mu$.
    \State Obtain
    $(\mathbf Q,\boldsymbol{\lambda},\Delta)$
    using \textbf{Algorithm} \ref{alg:pdrtr}.
    \State \textbf{if}
    $\max\{r_{\mathcal L},
    r_C(\mathbf Q,\boldsymbol{\lambda};0)\}
    \le\varepsilon$
    \textbf{then break}.
    \State Update $\mu=\theta_\mu\mu^\nu$ and
    $\Delta=\max\{\Delta,\Delta_{\min}^{\mathrm{init}}\}$.
\EndFor
\Statex \textbf{Output:}
$\mathbf W$ and $\mathbf X=\Phi(\mathbf U)$.
\end{algorithmic}
\end{algorithm}

\subsection{Convergence Analysis}
For \textbf{Algorithm} \ref{alg:pdrtr}, the trial step obtained by \textbf{Algorithm} \ref{alg:tcg} satisfies the Cauchy decrease condition \cite{absil2007trust}
\begin{equation}
\label{eq:cauchy_decrease}
\begin{aligned}
m_\mu(0)-m_\mu(\boldsymbol{\xi})
\ge {}&
\frac12\|\operatorname{grad}F_\mu(\mathbf Q)\|_{\mathbf Q}\\
&\times\min\!\left\{
\Delta,\,
\frac{\|\operatorname{grad}F_\mu(\mathbf Q)\|_{\mathbf Q}}
{\|\mathcal H\|_{\mathbf Q}}
\right\},
\end{aligned}
\end{equation}
where \(\|\mathcal H\|_{\mathbf Q}=\sup_{\|\boldsymbol\zeta\|_{\mathbf Q}=1}\|\mathcal H[\boldsymbol\zeta]\|_{\mathbf Q}\). Under the acceptance rule in \eqref{eq:primal_update}, each accepted trust-region step satisfies
\begin{equation}
\label{eq:sufficient_decrease}
F_\mu(\mathbf Q)-F_\mu(\mathbf Q^+)
\ge
\rho'\bigl[m_\mu(0)-m_\mu(\boldsymbol{\xi})\bigr].
\end{equation}
For fixed $\mu$, consider an infinite sequence of iterates $\{\mathbf Q^{(\ell)}\}$ generated by \textbf{Algorithm} \ref{alg:pdrtr}. It follows from \eqref{eq:sufficient_decrease} that the corresponding sequence of objective values $\{F_\mu(\mathbf Q^{(\ell)})\}$ is nonincreasing. Moreover, the compactness of $\mathcal M$ and the boundedness of the length slacks ensure that $F_\mu$ is bounded below on its feasible domain. Hence, the sequence of objective values converges.

For \textbf{Algorithm} \ref{alg:ripmo}, let \(\{(\mathbf Q^t,\boldsymbol\lambda^t)\}\) denote the outer iterates returned by \textbf{Algorithm} \ref{alg:pdrtr}, with associated barrier parameters \(\{\mu_t\}\). If these iterates are strictly feasible with \(\boldsymbol\lambda^t>0\) and satisfy \(r_{\mathcal L}\le\varepsilon_{\mathcal L}\) and \(r_C\le\varepsilon_C\), the tolerance updates ensure that the barrier KKT residuals in \eqref{eq:barrier_kkt} vanish as \(\mu_t\) approaches zero. Consequently,
\begin{equation}
\label{eq:limiting_kkt_residual}
\Psi(\mathbf Q^t,\boldsymbol\lambda^t;0)
=
\Psi(\mathbf Q^t,\boldsymbol\lambda^t;\mu_t)
+
\begin{bmatrix}
0\\
\mu_t\mathbf1_N
\end{bmatrix}
\to0.
\end{equation}
Let $\bar{\mathbf Q}$ be a feasible accumulation point with the active set $\mathcal A=\{n\mid g_n(\bar{\mathbf Q})=0\}$. It follows from \eqref{eq:waveguide_length_constraint} that each active constraint has a nonzero Riemannian gradient supported on its corresponding waveguide block. The gradients $\operatorname{grad}g_n(\bar{\mathbf Q})$ for $n\in\mathcal A$ are therefore linearly independent, ensuring that the linear independence constraint qualification (LICQ) holds. Consequently, the limiting relation in \eqref{eq:limiting_kkt_residual} implies that $\bar{\mathbf Q}$ satisfies the KKT conditions of $(\text{P3})$ \cite{obara2026primal}. When the lower bound in \eqref{const:length} and constraint \eqref{const:space} hold strictly at \(\bar{\mathbf X}=\Phi(\bar{\mathbf U})\), the lift is locally invertible, so \((\bar{\mathbf X}, \bar{\mathbf W})\) also satisfies the KKT conditions of (P1).
\subsection{Complexity Analysis}
The computational complexity of the proposed RIPMO framework is dominated by the gradient evaluations and the iterative solution of the trust-region subproblems. Specifically, calculating $\nabla_{\mathbf W}F_\mu(\mathbf Q)$ and $\nabla_{\mathbf U}F_\mu(\mathbf Q)$ requires $\mathcal O(PNK^2)$ and $\mathcal O(PNK^2+PMNK)$ operations, respectively. The dominant operation in each tCG iteration is the evaluation of $\mathcal H[\mathbf d]$ with a complexity of $\mathcal O(PNK^2+PMNK)$. Note that the curvature information is thus exploited at the same complexity order as a joint gradient evaluation without constructing a basis for $T_{\mathbf Q}\mathcal M$ or an explicit matrix representation of $\mathcal H$ \cite{boumal2023introduction}. Accordingly, the computational complexity per iteration of the proposed RIPMO framework is $\mathcal O(I_1I_2(PNK^2+PMNK))$, where $I_1$ and $I_2$ denote the maximum numbers of iterations of \textbf{Algorithms} \ref{alg:tcg} and \ref{alg:pdrtr}, respectively.

\section{Simulation Results}\label{Sec:results}
In this section, we present simulations to evaluate the performance of the proposed RIPMO framework in the multi-user, multi-carrier wideband PASS. We consider a rectangular service region \([0, L]\times[0,10]\ \mathrm{m}^2\) on the \(xy\)-plane, where users are uniformly distributed as illustrated in Fig. \ref{fig_pass}. The waveguides extend along the \(x\)-axis and are equally spaced along the \(y\)-axis across the service region. For the PDRTR method, the initial and maximum trust-region radii are set to \(\Delta^0=0.5\) and \(\Delta_{\max}=4\), respectively. The acceptance threshold and radius shrinkage factor are \(\rho'=0.1\) and \(\gamma=0.25\), with multiplier-clipping parameters \(c_l=0.5\) and \(c_u=10^{20}\). The tCG stopping parameters are chosen as \(\kappa=0.1\) and \(\theta=1\). For the outer IPM iteration, the barrier parameter is initialized to \(\mu=0.1\), with reduction factor \(\theta_\mu=0.5\) and update exponent \(\nu=1.01\). The inner-tolerance coefficients are \(c_{\mathcal L}=1\) and \(c_C=10^{-3}\), and the final convergence threshold is \(\varepsilon=10^{-6}\). For initialization, the PAs are equally spaced within each waveguide to strictly satisfy the deployment constraints. The precoders are initialized using the regularized zero-forcing (RZF) matrix \((\mathbf H^{(p)})^H\bigl(\mathbf H^{(p)}(\mathbf H^{(p)})^H+KP\sigma_p^2\mathbf I_K/P_{\max}\bigr)^{-1}\), where \(\mathbf H^{(p)}=[\mathbf h_1^{(p)},\ldots,\mathbf h_K^{(p)}]^H\) is evaluated at the initial PA positions. Unless otherwise specified, we use the system parameters listed in Table~\ref{tab:system_parameters} and average the results over 100 independent realizations of the user locations.

\begin{table}[t]
\caption{System Parameters}
\label{tab:system_parameters}
\centering
\renewcommand{\arraystretch}{1.15}
\setlength{\tabcolsep}{4pt}
\begin{tabular}{|c|c|}
\hline
\textbf{Parameters} & \textbf{Value} \\
\hline
Number of waveguides & $N=4$ \\
\hline
Number of PAs per waveguide & $M=6$ \\
\hline
Number of users & $K=3$ \\
\hline
Number of subcarriers & $P=16$ \\
\hline
Carrier frequency & $f_c=28~\mathrm{GHz}$ \\
\hline
Bandwidth & $B=2~\mathrm{GHz}$ \\
\hline
Waveguide length & $L=10~\mathrm{m}$ \\
\hline
Waveguide height & $h=5~\mathrm{m}$\\
\hline
Minimum PA spacing & $\Delta_{\text{min}}= 	c/(2f_c)$\\
\hline
Waveguide cutoff frequency & $f_{\mathrm{cut}}=24~\mathrm{GHz}$ \\
\hline
Power allocation efficiency & $\alpha=0.9$\\
\hline
In-waveguide attenuation factor \cite{xu2026pinching} & $\alpha_g^{\mathrm{dB}}(f)\approx0.08\ \mathrm{dB/m}$ \\
\hline
Maximum transmit power & $P_{\max}=20~\mathrm{dBm}$ \\
\hline
Noise power spectral density & $N_0=-174~\mathrm{dBm/Hz}$ \\
\hline
\end{tabular}
\end{table}

For performance comparison, we consider the following schemes:
\begin{itemize}
    \item \textbf{Proposed:} \textbf{Algorithm}~\ref{alg:ripmo}, presented in Section~\ref{sec:ripmo}, jointly optimizes \(\mathbf X\) and \(\mathbf W\).
    \item \textbf{Ideal design:} The idealized design that allows the PA positions to vary independently across subcarriers yields a relaxed problem whose optimal value is an idealized upper bound. In the simulations, we solve this problem using \textbf{Algorithm}~\ref{alg:ripmo} to obtain a numerical reference.
    \item \textbf{Center-frequency design:} The design that uses only the channel at \(f_c\) to determine \(\mathbf X\) follows the method in \cite{Xu2026JointTransmitPASS}. With \(\mathbf X\) fixed, \(\mathbf W\) is then optimized using \textbf{Algorithm}~\ref{alg:pdrtr}.
    \item \textbf{PGA:} The design that uses projected gradient ascent \cite{zhang2026multiwaveguide}, \cite{xu2026pinching} jointly optimizes \(\mathbf X\) and \(\mathbf W\).
    \item \textbf{Separate design (Sep):} The separate design first determines \(\mathbf X\) by minimizing the aggregate wideband path loss using \textbf{Algorithm}~\ref{alg:ripmo}. With \(\mathbf X\) fixed, \(\mathbf W\) is optimized using the weighted minimum mean-square error (WMMSE) method \cite{shi2011iteratively},\cite{ha2018subchannel}.
    \item \textbf{Fixed-PASS:} The fixed-position design keeps \(\mathbf X\) at its initial value and optimizes only \(\mathbf W\) using \textbf{Algorithm}~\ref{alg:pdrtr}.
\end{itemize}

\subsection{Convergence Behavior Analysis}
\begin{figure}[!t]
    \centering
    \captionsetup[subfloat]{oneside,margin={0.085\columnwidth,0pt}}
    \subfloat[]{%
        \includegraphics[width=0.499\columnwidth]
        {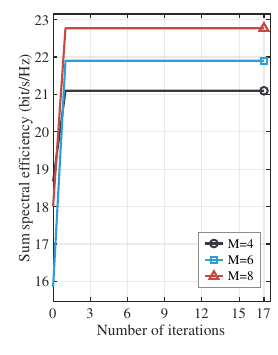}%
        \label{fig:conv_rate}%
    }\hfill
    \subfloat[]{%
        \includegraphics[width=0.499\columnwidth]
        {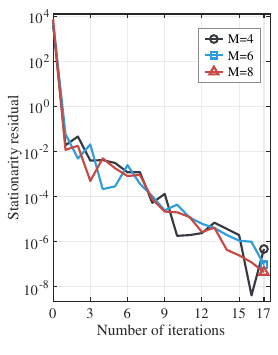}%
        \label{fig:conv_residual}%
    }
    \caption{Convergence behavior of the proposed RIPMO for different
    configurations: (a) sum spectral efficiency and
    (b) stationarity residual.}
    \label{fig:ripmo_convergence}
\end{figure}

Figure \ref{fig:ripmo_convergence} illustrates the convergence behavior of the proposed RIPMO for a single random realization of the user distribution, showing how the sum spectral efficiency and stationarity residual evolve over the outer iterations. It can be observed that the sum spectral efficiency increases sharply in the first outer iteration and remains nearly constant thereafter. Moreover, it is demonstrated that configurations with more PAs per waveguide achieve higher final sum spectral efficiencies. Even after the rate has stabilized, the stationarity residual continues to decrease overall despite some fluctuations, as the inner tolerances tighten with decreasing barrier parameter. The markers indicate the outer iteration at which each run satisfies the convergence threshold on the total KKT residual.

\subsection{Impact of Bandwidth}
\begin{figure}[t]
    \centering
    \includegraphics[width=\linewidth]{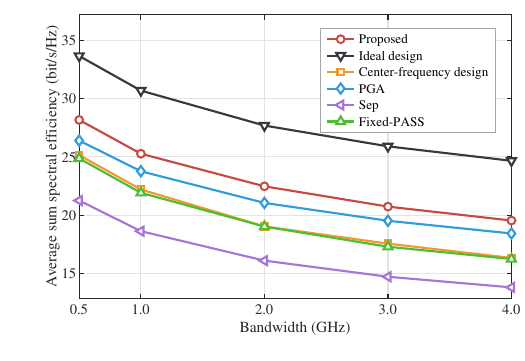}
    \caption{Average sum spectral efficiency versus bandwidth.}
    \label{fig:bandwidth_comparison}
\end{figure}

Figure \ref{fig:bandwidth_comparison} shows the average sum spectral efficiency of different schemes versus bandwidth. As the bandwidth increases, the spectral efficiency decreases for all schemes, partly due to the increased noise power per subcarrier under a fixed total transmit power budget. It is also worth noting that optimizing the PA positions only at $f_c$ brings little improvement over keeping them at their initial positions. This observation is consistent with the discussion in Section~\ref{Sec:phase_misalignment} on the limitations of center-frequency position design in wideband transmission. Meanwhile, by accounting for frequency selectivity and multiuser interference in PA position selection, PGA consistently outperforms both the center-frequency and path-loss-based designs. Unlike PGA, which relies solely on gradient information, RIPMO exploits the distinct manifold structures of the lifted position and precoding variables and incorporates local curvature into the joint search direction. At a bandwidth of 2 GHz, RIPMO achieves 18.1\% and 6.76\% higher average sum spectral efficiency than the center-frequency design and PGA, respectively. Moreover, among the implementable schemes, it comes closest to the ideal design with independent PA positions on each subcarrier while using a single set of PA positions for the entire band.

\subsection{Impact of User Load}
\begin{figure}[t]
    \centering
    \includegraphics[width=\columnwidth]{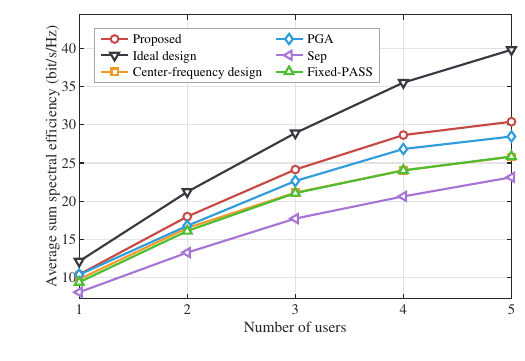}
    \caption{Average sum spectral efficiency versus the number of users for $N=5$.}
    \label{fig:user_count_comparison}
\end{figure}

Figure \ref{fig:user_count_comparison} compares the average sum spectral efficiency of the different schemes as the number of users varies. It can be observed that the sum spectral efficiency increases for all schemes, since the available spatial degrees of freedom allow more users to be served simultaneously. Among the schemes with shared PA positions, the proposed method consistently achieves the highest average sum spectral efficiency, followed by PGA. For a single user, the maximum SNR on each subcarrier is proportional to the effective channel gain at a given transmit power. The design therefore does not require a trade-off between strengthening the desired signal and suppressing interuser interference, and RIPMO improves upon PGA by only 0.26\%. With multiple users, the shared PA positions affect both the desired signal and interference at each user. To account for the resulting interaction between position and precoder updates, RIPMO exploits curvature information in its trust-region model. In particular, the gain over PGA reaches 7.19\% with two users, and the advantage persists at higher user loads.

\subsection{Impact of Waveguide Count}
\begin{figure}[t]
    \centering
    \includegraphics[width=\columnwidth]{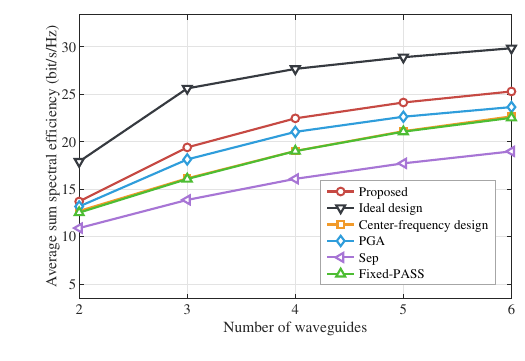}
    \caption{Average sum spectral efficiency versus the number of waveguides.}
    \label{fig:waveguide_count_comparison}
\end{figure}

The average sum spectral efficiency of each scheme is plotted against the number of waveguides in Fig. \ref{fig:waveguide_count_comparison}. All schemes benefit from adding waveguides because the extra spatial degrees of freedom give the precoders more flexibility to suppress multiuser interference. The gain is particularly pronounced at the transition from two to three waveguides, where the additional transmit dimension removes the rank limitation imposed by spatial overload. Meanwhile, the center-frequency design follows Fixed-PASS closely as the number of waveguides increases. Both schemes can exploit the added spatial dimensions through per-subcarrier precoding, and selecting the PA positions only at the center frequency brings little further improvement. In contrast, with three waveguides, the proposed RIPMO method achieves 20.2\% higher average sum spectral efficiency than the center-frequency design by jointly optimizing the shared PA positions and precoders across the band. Notably, the spectral efficiency gap between RIPMO and PGA widens as the number of waveguides increases, suggesting that RIPMO makes more effective use of the additional spatial DoFs.

\subsection{Impact of Transmit Power}
\begin{figure}[t]
    \centering
    \includegraphics[width=\columnwidth]{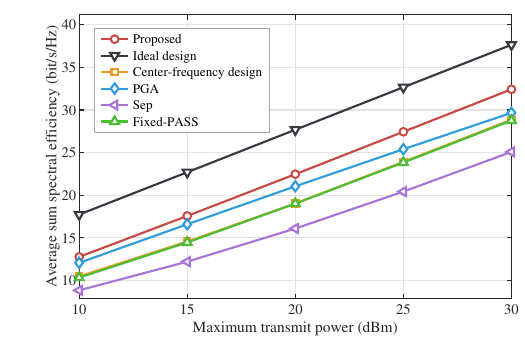}
    \caption{Average sum spectral efficiency versus the maximum transmit power.}
    \label{fig:power_comparison}
\end{figure}

Figure \ref{fig:power_comparison} illustrates how the average sum spectral efficiency of each scheme varies with the transmit power budget. A similar upward trend is observed for all schemes as the transmit power increases, since higher transmit power improves the received SINR. Among the implementable schemes, RIPMO consistently achieves the highest average sum spectral efficiency, with its advantage over PGA becoming more pronounced as the transmit power budget increases. At a common power budget of 25 dBm, RIPMO achieves 27.44 bit/s/Hz, compared with 23.92 bit/s/Hz for the center-frequency design and 25.39 bit/s/Hz for PGA. RIPMO thus requires a lower transmit power budget than either baseline to attain the same spectral efficiency.

\subsection{Impact of NLoS Propagation}
To evaluate the robustness of the proposed method to NLoS propagation, we consider a Rician channel that combines the LoS and scattered components. The channel of user \(k\) on subcarrier \(p\) is given by
\begin{equation}
\mathbf h_k^{(p)}(\mathbf X;K_{\mathrm R})
=
\sqrt{\frac{K_{\mathrm R}}{1+K_{\mathrm R}}}\,
\mathbf h_k^{(p)}(\mathbf X)
+
\sqrt{\frac{1}{1+K_{\mathrm R}}}\,
\mathbf h_{k,\mathrm{NLoS}}^{(p)}(\mathbf X),
\end{equation}
where \(\mathbf h_k^{(p)}(\mathbf X)\) is the LoS channel defined earlier in \eqref{eq:channel} and \(K_{\mathrm R}\) is the Rician factor on a linear scale. The NLoS component is modeled as \(\mathbf h_{k,\mathrm{NLoS}}^{(p)}(\mathbf X)=\zeta_k\sum_{s=1}^{3}z_{k,s}\mathbf h_{k,s}^{(p)}(\mathbf X)\), where \(\mathbf h_{k,s}^{(p)}(\mathbf X)\) is the single-bounce channel response via scatterer \(s\), \(z_{k,s}\) are independent \(\mathcal{CN}(0,1)\) path gains, and \(\zeta_k\) is the power normalization factor for user \(k\).

\begin{figure}[t]
    \centering
    \includegraphics[width=\columnwidth]{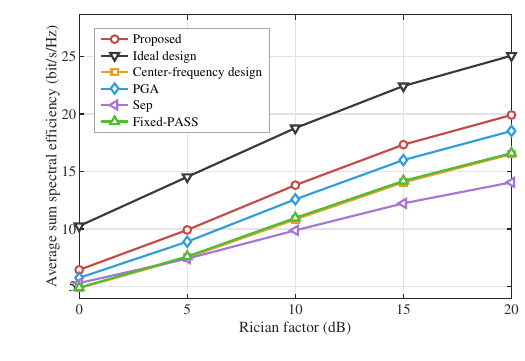}
    \caption{Average sum spectral efficiency versus the Rician factor.}
    \label{fig:nlos_robustness_comparison}
\end{figure}

Figure \ref{fig:nlos_robustness_comparison} compares the average sum spectral efficiency as the Rician factor varies. For each scheme, the PA positions and precoders are obtained under the LoS model and held fixed during evaluation. As the Rician factor decreases, the stronger scattered component increases the mismatch with the LoS channel used for design, reducing the sum spectral efficiency of all schemes. Nevertheless, the LoS-based RIPMO design maintains the highest average sum spectral efficiency among the implementable schemes over the range of Rician factors. Specifically, at a Rician factor of 0 dB, RIPMO still outperforms PGA by 12.1\% without reoptimizing the PA positions or precoders. These results indicate that the performance advantage of RIPMO can be retained even in the presence of NLoS propagation.

\section{Conclusion}\label{Sec:conclusion}
In this paper, we have investigated the joint design of transmit and pinching beamforming for wideband multiuser PASS with multiple waveguides. To maximize the sum rate over the entire band, we developed a RIPMO framework by exploiting the structure of the PA deployment constraints and constructing a PMS for the precoders and reparameterized position variables. Within this framework, the PDRTR method was employed to solve successive barrier subproblems and exploit the coupling between the two sets of variables through joint updates. Numerical results have revealed that optimizing the PA positions solely at the center frequency brings little improvement over fixed PA positions in wideband transmission. More importantly, the proposed RIPMO framework has achieved higher sum spectral efficiency than the projected gradient ascent method, particularly in multiuser scenarios. Its advantage also became more pronounced as the number of waveguides increased, suggesting that the proposed joint design can make better use of the additional spatial DoFs.

\appendices
\section{Derivations of Euclidean Gradients} \label{app:A}
To derive the joint Euclidean gradients \eqref{eq:euclidean_grad}, we first define the interference-plus-noise power as \(I_k^{(p)}=\sum_{j\in\mathcal I_K\setminus\{k\}}|(\mathbf h_k^{(p)})^H\mathbf w_j^{(p)}|^2+\sigma_p^2\), for \(k\in\mathcal I_K\) and \(p\in\mathcal I_P\). For the gradient with respect to $\mathbf{W}$, we can obtain
\begin{equation}
\frac{\partial R_k^{(p)}}{\partial(\mathbf w_j^{(p)})^*}
=
\frac{1}{(1+\gamma_k^{(p)})\ln 2}
\frac{\partial\gamma_k^{(p)}}{\partial(\mathbf w_j^{(p)})^*},
\end{equation}
where differentiation of the SINR gives
\begin{equation}
\frac{\partial\gamma_k^{(p)}}{\partial(\mathbf w_j^{(p)})^*}
=
\begin{cases}
\dfrac{\mathbf h_k^{(p)}(\mathbf h_k^{(p)})^H\mathbf w_k^{(p)}}
{I_k^{(p)}},
&j=k,\\[6pt]
-\dfrac{\gamma_k^{(p)}\mathbf h_k^{(p)}(\mathbf h_k^{(p)})^H\mathbf w_j^{(p)}}
{I_k^{(p)}},
&j\ne k.
\end{cases}
\end{equation}
Since the barrier term is independent of \(\mathbf W\), we can obtain the gradient with respect to the precoding matrix as
\begin{equation}
\nabla_{\mathbf W}F_\mu(\mathbf Q)
=
-2\sum_{k\in\mathcal I_K}
\left[
\frac{\partial R_k^{(1)}}{\partial(\mathbf w_1^{(1)})^*},
\ldots,
\frac{\partial R_k^{(P)}}{\partial(\mathbf w_K^{(P)})^*}
\right].
\end{equation}

For the gradient with respect to \(\mathbf U\), we first differentiate \(R_k^{(p)}\) with respect to the PA positions, which gives
\begin{equation}
\frac{\partial R_k^{(p)}}{\partial x_{m,n}}
=
\frac{2}{(1+\gamma_k^{(p)})\ln 2}
\Re\!\left\{
\frac{\partial\gamma_k^{(p)}}{\partial h_{k,n}}
\frac{\partial h_{k,n}(\mathbf X,f_p)}{\partial x_{m,n}}
\right\},
\end{equation}
where 
\begin{equation}
\begin{aligned}
\frac{\partial\gamma_k^{(p)}}{\partial h_{k,n}}
&=
\frac{1}{I_k^{(p)}}\Big[
w_{n,k}^{(p)}
(\mathbf w_k^{(p)})^H\mathbf h_k^{(p)}
\\
&-\gamma_k^{(p)} \sum_{j\in\mathcal I_K\setminus\{k\}}
w_{n,j}^{(p)}
(\mathbf w_j^{(p)})^H\mathbf h_k^{(p)}
\Big],
\end{aligned}
\end{equation}
and \(w_{n,j}^{(p)}\) denotes the \((n,j)\)-th entry of \(\mathbf W^{(p)}\). To compute $\partial h_{k,n}/\partial x_{m,n}$, we define the waveguide attenuation factor as \(A_{m,n}^{(p)}=e^{-\alpha_g(f_p)x_{m,n}}\) and the total propagation phase as \(\varphi_{k,m,n}^{(p)}=\beta_g(f_p)x_{m,n}+2\pi f_pr_{k,m,n}/c\). Then we can obtain 
\begin{equation}
\begin{aligned}
\frac{\partial h_{k,n}(\mathbf X,f_p)}{\partial x_{m,n}}
&=\sqrt{\rho}\,\eta(f_p)
A_{m,n}^{(p)}e^{-\mathrm j\varphi_{k,m,n}^{(p)}}
\Bigl[
\frac{x_k-x_{m,n}}{r_{k,m,n}^{3}}
\\
&{}-\frac{\alpha_g(f_p)}{r_{k,m,n}}
-\frac{\mathrm j}{r_{k,m,n}}
\frac{\partial\varphi_{k,m,n}^{(p)}}{\partial x_{m,n}}
\Bigr].
\end{aligned}
\end{equation}
Applying the chain rule to the position mapping \(\mathbf X=\Phi(\mathbf U)\) gives
\begin{equation}
\frac{\partial R_k^{(p)}}{\partial\mathbf u_{m,n}}
=
-\ell\mathbf e_1
\sum_{i=m}^{M}
\frac{\partial R_k^{(p)}}{\partial x_{i,n}}.
\end{equation}
The partial derivatives of the length constraint with respect to $\mathbf{U}_n$ give \(\partial g_n(\mathbf Q)/\partial\mathbf U_n=\ell\mathbf e_1\mathbf1_M^T\), so we can obtain the gradient with respect to the auxiliary position matrix as
\begin{equation}
\begin{aligned}
\nabla_{\mathbf U}F_\mu(\mathbf Q)
&={}-\sum_{p\in\mathcal I_P}\sum_{k\in\mathcal I_K}
\left[
\frac{\partial R_k^{(p)}}{\partial\mathbf u_{1,1}},
\ldots,
\frac{\partial R_k^{(p)}}{\partial\mathbf u_{M,N}}
\right]
\\
&-\mu\ell
\left[
\frac{1}{g_1(\mathbf Q)}\mathbf e_1\mathbf1_M^T,
\ldots,
\frac{1}{g_N(\mathbf Q)}\mathbf e_1\mathbf1_M^T
\right].
\end{aligned}
\end{equation}
\bibliographystyle{IEEEtran}
\bibliography{ref}

@ARTICLE{wang2023road,
  author={Wang, Cheng-Xiang and You, Xiaohu and Gao, Xiqi and Zhu, Xiuming and Li, Zixin and Zhang, Chuan and Wang, Haiming and Huang, Yongming and Chen, Yunfei and Haas, Harald and Thompson, John S. and Larsson, Erik G. and Renzo, Marco Di and Tong, Wen and Zhu, Peiying and Shen, Xuemin and Poor, H. Vincent and Hanzo, Lajos},
  journal={{IEEE Commun. Surveys Tuts.}},
  title={On the Road to {6G}: Visions, Requirements, Key Technologies, and Testbeds},
  year={2023},
  month={Secondquarter},
  volume={25},
  number={2},
  pages={905--974},
  doi={10.1109/COMST.2023.3249835}
}

@ARTICLE{marzetta2010noncooperative,
  author={Marzetta, Thomas L.},
  journal={{IEEE Trans. Wireless Commun.}},
  title={Noncooperative Cellular Wireless with Unlimited Numbers of Base Station Antennas},
  year={2010},
  month={Nov.},
  volume={9},
  number={11},
  pages={3590--3600},
  doi={10.1109/TWC.2010.092810.091092}
}

@ARTICLE{elhoushy2022cell,
  author={Elhoushy, Salah and Ibrahim, Mohamed and Hamouda, Walaa},
  journal={{IEEE Commun. Surveys Tuts.}},
  title={Cell-Free Massive {MIMO}: A Survey},
  year={2022},
  month={Firstquarter},
  volume={24},
  number={1},
  pages={492--523},
  doi={10.1109/COMST.2021.3123267}
}

@ARTICLE{wang2024tutorial,
  author={Wang, Zhe and Zhang, Jiayi and Du, Hongyang and Niyato, Dusit and Cui, Shuguang and Ai, Bo and Debbah, Mérouane and Letaief, Khaled B. and Poor, H. Vincent},
  journal={{IEEE Commun. Surveys Tuts.}},
  title={A Tutorial on Extremely Large-Scale {MIMO} for {6G}: Fundamentals, Signal Processing, and Applications},
  year={2024},
  month={Thirdquarter},
  volume={26},
  number={3},
  pages={1560--1605},
  doi={10.1109/COMST.2023.3349276}
}

@ARTICLE{zhu2024modeling,
  author={Zhu, Lipeng and Ma, Wenyan and Zhang, Rui},
  journal={{IEEE Trans. Wireless Commun.}},
  title={Modeling and Performance Analysis for Movable Antenna Enabled Wireless Communications},
  year={2024},
  month={Jun.},
  volume={23},
  number={6},
  pages={6234--6250},
  doi={10.1109/TWC.2023.3330887}
}

@ARTICLE{zhu2024performance,
  author={Zhu, Lipeng and Ma, Wenyan and Xiao, Zhenyu and Zhang, Rui},
  journal={{IEEE Trans. Wireless Commun.}},
  title={Performance Analysis and Optimization for Movable Antenna Aided Wideband Communications},
  year={2024},
  month={Dec.},
  volume={23},
  number={12},
  pages={18653--18668},
  doi={10.1109/TWC.2024.3471698}
}

@ARTICLE{wong2021fluid,
  author={Wong, Kai-Kit and Shojaeifard, Arman and Tong, Kin-Fai and Zhang, Yangyang},
  journal={{IEEE Trans. Wireless Commun.}},
  title={Fluid Antenna Systems},
  year={2021},
  month={Mar.},
  volume={20},
  number={3},
  pages={1950--1962},
  doi={10.1109/TWC.2020.3037595}
}

@ARTICLE{wong2023slow,
  author={Wong, K.-K. and Morales-Jimenez, D. and Tong, K.-F. and Chae, C.-B.},
  journal={{IEEE Trans. Commun.}},
  title={Slow Fluid Antenna Multiple Access},
  year={2023},
  month={May},
  volume={71},
  number={5},
  pages={2831--2846},
  doi={10.1109/TCOMM.2023.3255904}
}

@ARTICLE{wu2019intelligent,
  author={Wu, Qingqing and Zhang, Rui},
  journal={{IEEE Trans. Wireless Commun.}},
  title={Intelligent Reflecting Surface Enhanced Wireless Network via Joint Active and Passive Beamforming},
  year={2019},
  month={Nov.},
  volume={18},
  number={11},
  pages={5394--5409},
  doi={10.1109/TWC.2019.2936025}
}

@ARTICLE{wu2020beamforming,
  author={Wu, Qingqing and Zhang, Rui},
  journal={{IEEE Trans. Commun.}},
  title={Beamforming Optimization for Wireless Network Aided by Intelligent Reflecting Surface With Discrete Phase Shifts},
  year={2020},
  month={Mar.},
  volume={68},
  number={3},
  pages={1838--1851},
  doi={10.1109/TCOMM.2019.2958916}
}

@ARTICLE{zhao2026pinching,
  author={Zhao, Jingjing and Song, Haowen and Mu, Xidong and Cai, Kaiquan and Zhu, Yanbo and Liu, Yuanwei},
  journal={{IEEE Trans. Commun.}},
  title={Pinching-Antenna Systems-Enabled Multi-User Communications: Transmission Structures and Beamforming Optimization},
  year={2026},
  volume={74},
  pages={2316--2330},
  doi={10.1109/TCOMM.2025.3643993}
}

@ARTICLE{liu2026tutorial,
  author={Liu, Yuanwei and Jiang, Hao and Xu, Xiaoxia and Wang, Zhaolin and Guo, Jia and Ouyang, Chongjun and Mu, Xidong and Ding, Zhiguo and Nallanathan, Arumugam and Karagiannidis, George K. and Schober, Robert},
  journal={{IEEE Trans. Commun.}},
  title={Pinching-Antenna Systems ({PASS}): A Tutorial},
  year={2026},
  volume={74},
  pages={4881--4918},
  doi={10.1109/TCOMM.2026.3658289}
}

@article{suzuki2022pinching,
  title={Pinching antenna: Using a dielectric waveguide as an antenna},
  author={Fukuda, Atsushi and Yamamoto, Hiroto and Okazaki, Hiroshi and Suzuki, Yasunori and Kawai, Kunihiro},
  journal={{NTT DOCOMO Tecnical J.}},
  volume={23},
  number={3},
  pages={5--12},
  year={2022},
  month={Jan.}
}

@ARTICLE{xu2025rate,
  author={Xu, Yanqing and Ding, Zhiguo and Karagiannidis, George K.},
  journal={{IEEE Wireless Commun. Lett.}},
  title={Rate Maximization for Downlink Pinching-Antenna Systems},
  year={2025},
  month={May},
  volume={14},
  number={5},
  pages={1431--1435},
  doi={10.1109/LWC.2025.3543889}
}

@ARTICLE{xu2026power,
  author={Xu, Xiaoxia and Mu, Xidong and Wang, Zhaolin and Liu, Yuanwei and Nallanathan, Arumugam},
  journal={{IEEE Trans. Commun.}},
  title={Pinching-Antenna Systems ({PASS}): Power Radiation Model and Optimal Beamforming Design},
  year={2026},
  volume={74},
  pages={2160--2175},
  doi={10.1109/TCOMM.2025.3636083}
}

@ARTICLE{zhou2026spectral,
  author={Zhou, Zihao and Wang, Zhaolin and Liu, Yuanwei},
  journal={{IEEE Trans. Commun.}},
  title={Spectral and Energy Efficiency Tradeoff for Pinching-Antenna Systems},
  year={2026},
  volume={74},
  pages={8283--8299},
  doi={10.1109/TCOMM.2026.3686738}
}

@ARTICLE{bereyhi2026mimo,
  author={Bereyhi, Ali and Ouyang, Chongjun and Asaad, Saba and Ding, Zhiguo and Vincent Poor, H.},
  journal={{IEEE Trans. Commun.}},
  title={{MIMO}-{PASS}: Uplink and Downlink Transmission via {MIMO} Pinching-Antenna Systems},
  year={2026},
  volume={74},
  pages={5701--5716},
  doi={10.1109/TCOMM.2026.3668156}
}

@ARTICLE{li2026joint,
  author={Li, Tianyu and Teh, Kah Chan and Cheng, Tee Hiang and Cheng, Yanyu and Geng, Yue},
  journal={{IEEE Wireless Commun. Lett.}},
  title={Joint Manifold Optimization for Max--Min Fairness in Pinching-Antenna Systems},
  year={2026},
  volume={15},
  pages={6367--6371},
  doi={10.1109/LWC.2026.3750377}
}

@INPROCEEDINGS{jiang2026switched,
  author={Jiang, Wei and Schotten, Hans D.},
  booktitle={Proc. IEEE 104th Veh. Technol. Conf. ({VTC2026-Fall})},
  title={Switched-Feed Pinching-Antenna Systems for Wideband Terahertz Communications},
  year={2026},
  pages={1--5},
  doi={10.1109/VTC2026-Fall68024.2026.11758062}
}

@INPROCEEDINGS{zhou2025channel,
  author={Zhou, Gui and Papanikolaou, Vasilis K. and Ding, Zhiguo and Schober, Robert},
  title={Channel Estimation for {mmWave} Pinching-Antenna Systems},
  booktitle={Proc. IEEE 26th Int. Workshop Signal Process. Artif. Intell. Wireless Commun. ({SPAWC})},
  year={2025},
  pages={1--5},
  doi={10.1109/SPAWC66079.2025.11143413}
}

@article{Wang2025PinchingAntenna,
  author  = {Zhaolin Wang and Chongjun Ouyang and Xidong Mu and Yuanwei Liu and Zhiguo Ding},
  title   = {Modeling and Beamforming Optimization for {Pinching-Antenna Systems}},
  journal = {IEEE Trans. Commun.},
  year    = {2025},
  month   = dec,
  volume  = {73},
  number  = {12},
  pages   = {13904--13919},
  doi     = {10.1109/TCOMM.2025.3621049}
}

@article{Xu2026JointTransmitPASS,
  author  = {Xiaoxia Xu and Xidong Mu and Yuanwei Liu and Arumugam Nallanathan},
  title   = {Joint Transmit and Pinching Beamforming for {Pinching Antenna System (PASS)}: Optimization-Based or Learning-Based?},
  journal = {IEEE Trans. Wireless Commun.},
  year    = {2026},
  volume  = {25},
  pages   = {11449--11464},
  doi     = {10.1109/TWC.2026.3658451}
}

@article{Sun2026MultiuserBeamforming,
  author  = {Mingjun Sun and Chongjun Ouyang and Shaochuan Wu and Yuanwei Liu},
  title   = {Multiuser Beamforming for Pinching-Antenna Systems: An Element-Wise Optimization Framework},
  journal = {IEEE Trans. Wireless Commun.},
  year    = {2026},
  volume  = {25},
  pages   = {6538--6552},
  doi     = {10.1109/TWC.2025.3625377}
}

@article{Zhou2026GradientMetaLearning,
  author  = {Kang Zhou and Weixi Zhou and Donghong Cai and Xianfu Lei and Yanqing Xu and Zhiguo Ding and Pingzhi Fan},
  title   = {A Gradient Meta-Learning Joint Optimization for Beamforming and Antenna Position in {Pinching-Antenna Systems}},
  journal = {IEEE Trans. Commun.},
  year    = {2026},
  volume  = {74},
  pages   = {1099--1112},
  doi     = {10.1109/TCOMM.2025.3634205}
}

@article{Ding2025FlexibleAntenna,
  author  = {Zhiguo Ding and Robert Schober and H. Vincent Poor},
  title   = {Flexible-Antenna Systems: A {Pinching-Antenna} Perspective},
  journal = {IEEE Trans. Commun.},
  year    = {2025},
  month   = oct,
  volume  = {73},
  number  = {10},
  pages   = {9236--9253},
  doi     = {10.1109/TCOMM.2025.3555866}
}

@inbook{Collin1991TransverseEM,
  author    = {Robert E. Collin},
  title     = {Transverse Electromagnetic Waves},
  booktitle = {Field Theory of Guided Waves},
  year      = {1991},
  pages     = {173--245},
  doi       = {10.1109/9780470544648.ch3}
}

@article{Xiao2025FrequencySelective,
  author  = {Jian Xiao and Ji Wang and Ming Zeng and Yuanwei Liu and George K. Karagiannidis},
  title   = {Frequency-Selective Modeling and Analysis for {OFDM}-Integrated Wideband {Pinching-Antenna Systems}},
  journal = {IEEE Wireless Commun. Lett.},
  year    = {2025},
  month   = nov,
  volume  = {14},
  number  = {11},
  pages   = {3500--3504},
  doi     = {10.1109/LWC.2025.3596094}
}

@article{levin2025effect,
  author={Levin, E. and Kileel, J. and Boumal, N.},
  title={The Effect of Smooth Parametrizations on Nonconvex Optimization Landscapes},
  journal={{Math. Program.}},
  year={2025},
  month={Jan.},
  volume={209},
  pages={63--111},
  doi={10.1007/s10107-024-02058-3}
}

@article{forsgren2002interior,
  author={Forsgren, Anders and Gill, Philip E and Wright, Margaret H},
  title={Interior Methods for Nonlinear Optimization},
  journal={{SIAM Rev.}},
  year={2002},
  month={Jan.},
  volume={44},
  number={4},
  pages={525--597},
  doi={10.1137/S0036144502414942}
}

@article{obara2026primal,
  author={Obara, Mitsuaki and Okuno, Takayuki and Takeda, Akiko},
  title={A Primal-Dual Interior Point Trust Region Method for Second-Order Stationary Points of Riemannian Inequality-Constrained Optimization Problems},
  journal={{SIAM J. Optim.}},
  year={2026},
  month={Sep.},
  volume={36},
  number={3},
  pages={1837--1866},
  doi={10.1137/25M1763871}
}

@book{boumal2023introduction,
  title={An introduction to optimization on smooth manifolds},
  author={Boumal, Nicolas},
  year={2023},
  publisher={Cambridge University Press}
}

@INPROCEEDINGS{zhang2026multiwaveguide,
  author={Zhang, Yue and Fu, Yaru and Liu, Pei and Liu, Yalin and Hung, Kevin},
  title={Multi-Waveguide Pinching Antenna Placement Optimization for Rate Maximization},
  booktitle={Proc. IEEE Int. Conf. Commun. ({ICC})},
  year={2026},
  pages={1--6},
  doi={10.1109/ICC59461.2026.11587876}
}

@article{conn2000primal,
  author={Conn, Andrew R and Gould, Nicholas IM and Orban, Dominique and Toint, Philippe L},
  title={A Primal-Dual Trust-Region Algorithm for Non-Convex Nonlinear Programming},
  journal={{Math. Program.}},
  year={2000},
  month={Apr.},
  volume={87},
  number={2},
  pages={215--249},
  doi={10.1007/s101070050112}
}

@article{absil2007trust,
  author={Absil, P-A and Baker, Christopher G and Gallivan, Kyle A},
  title={Trust-Region Methods on Riemannian Manifolds},
  journal={{Found. Comput. Math.}},
  year={2007},
  month={Jul.},
  volume={7},
  number={3},
  pages={303--330},
  doi={10.1007/s10208-005-0179-9}
}

@article{steihaug1983conjugate,
  author={Steihaug, Trond},
  title={The Conjugate Gradient Method and Trust Regions in Large Scale Optimization},
  journal={{SIAM J. Numer. Anal.}},
  year={1983},
  month={Jun.},
  volume={20},
  number={3},
  pages={626--637}
}

@ARTICLE{xu2026pinching,
  author={Xu, Yanqing and Ding, Zhiguo and Schober, Robert and Chang, Tsung-Hui},
  journal={{IEEE Trans. Wireless Commun.}},
  title={Pinching-Antenna Systems With In-Waveguide Attenuation: Performance Analysis and Algorithm Design},
  year={2026},
  volume={25},
  pages={14564--14580},
  doi={10.1109/TWC.2026.3676036}
}

@ARTICLE{ha2018subchannel,
  author={Ha, Vu Nguyen and Nguyen, Duy H. N. and Frigon, Jean-François},
  journal={{IEEE Trans. Wireless Commun.}},
  title={Subchannel Allocation and Hybrid Precoding in Millimeter-Wave {OFDMA} Systems},
  year={2018},
  month={Sep.},
  volume={17},
  number={9},
  pages={5900--5914},
  doi={10.1109/TWC.2018.2851230}
}

@ARTICLE{shi2011iteratively,
  author={Shi, Qingjiang and Razaviyayn, Meisam and Luo, Zhi-Quan and He, Chen},
  journal={{IEEE Trans. Signal Process.}},
  title={An Iteratively Weighted {MMSE} Approach to Distributed Sum-Utility Maximization for a {MIMO} Interfering Broadcast Channel},
  year={2011},
  month={Sep.},
  volume={59},
  number={9},
  pages={4331--4340},
  doi={10.1109/TSP.2011.2147784}
}

\newpage

 

% \end{IEEEbiography}



\vfill

\end{document}